\documentclass[a4paper, fleqn]{cas-sc}
\usepackage[authoryear]{natbib}
\def\tsc#1{\csdef{#1}{\textsc{\lowercase{#1}}\xspace}}
\tsc{WGM}
\tsc{QE}
\begin{document}
\let\WriteBookmarks\relax
\def\floatpagepagefraction{0.3}
\shorttitle{Black Hole Magnetospheres Resolved with PINNs}    
\shortauthors{Karydianakis, Rigas, Contopoulos \& Nathanail}  
\title [mode = title]{Black Hole Magnetospheres Resolved with Physics-Informed Neural Networks}  

\author[1,2]{Georgios Karydianakis}[orcid=0009-0008-0888-7589]
\cormark[1]
\ead{gkarydia@phys.uoa.gr}
\credit{Conceptualization, Methodology, Software, Formal analysis, Data Curation, Writing - Original Draft}
\affiliation[1]{organization={Department of Physics, National and Kapodistrian University of Athens},
      addressline={University Campus Zografos}, 
      city={Athens},
      postcode={GR 15784}, 
      country={Greece}}
\author[2,3]{Spyros Rigas}[orcid=0009-0009-2352-8709]
\ead{spyrigas@uoa.gr}
\credit{Methodology, Software, Formal analysis,  Writing - Original Draft}
\affiliation[2]{organization={Research Center for Astronomy and Applied Mathematics, Academy of Athens},
            addressline={Soranou Efesiou 4}, 
            city={Athens},
            postcode={GR 11527}, 
            country={Greece}}
\affiliation[3]{organization={Department of Digital Industry Technologies, School of Science, National and Kapodistrian University of Athens},
            city={Psachna},
            postcode={GR 34400}, 
            country={Greece}}
\cortext[1]{Corresponding author}
\author[2]{Ioannis Contopoulos}[orcid=0000-0001-6890-4143]
\ead{icontop@Academyofathens.gr}
\credit{Conceptualization, Supervision, Validation, Writing - Original Draft}
\author[2]{Antonios Nathanail}[orcid=0000-0002-1655-9912]
\ead{anathanail@Academyofathens.gr}
\credit{Supervision, Validation, Funding acquisition}
\begin{abstract}
We employ Physics-Informed Neural Networks (PINNs) to fully resolve the steady state of Kerr Black Hole (BH) Magnetospheres. A Kerr BH is an axisymmetric solution of the Einstein equations of General Relativity resembling a point-object mass rotating around a stable axis. Prior to this work, solutions had only examined the very fast or very slowly rotating regimes. Our method bypasses the iterative scheme previously necessary for the critical light surfaces of the system to be penetrated continuously, guaranteeing smoothness. We find that curvature-aware optimization is critical for the convergence and accuracy of the neural networks, and perform an ablation study to quantify the effect of each element of our framework. Our study demonstrates the ability of PINNs to smoothly penetrate critical surfaces, in particular the BH magnetosphere's light surfaces. Notably, this feature allows for a vast extension of known solutions to effectively the entire parameter space. Our code is publicly released as the open-source library \texttt{GRFFEPINN}, in an effort to motivate and assist in further adoption of the technique by the scientific community.
\end{abstract}
\begin{highlights}
\item The force-free magnetosphere of an axisymmetric rotating black hole is resolved in the monopole and paraboloidal configurations.
\item The problem is studied with both first-order and curvature-aware optimizers in a comparative study.
\item Our framework is validated by reproducing existing solutions and then utilized to produce new solutions for an extended physical parameter set.
\item An ablation study allows for the quantification of the contribution of each framework element to convergence.
\item The code is publicly released as the open-source library \texttt{GRFFEPINN}.
\end{highlights}
\begin{keywords}
 Magnetohydrodynamics \sep Kerr Black Holes \sep Computational Physics \sep Physics-Informed Neural Networks \sep Scientific Machine Learning \sep 
\end{keywords}
\maketitle
\section{Introduction}\label{sec:1}
Black Holes (BHs) are objects predicted by Einstein's General Theory of Relativity. Kerr BHs \citep{Kerr1963} constitute an exact solution to the Einstein equations, namely a dimensionless body of mass $M$ and spin parameter $a=J/Mc$ (where $J$ is the angular momentum and $c$ is the speed of light in vacuum). The first solution to the Einstein equations, the Schwarzschild metric \citep{Schwarzschild1916}, is merely a special case of the Kerr solution for a non-rotating BH ($a=0$). According to the no-hair theorem \citep{NoHair}, all stationary BHs with no electric charge are uniquely defined by these two parameters. Additionally, all observed BHs lie within the Kerr family \citep{2021ARAnA..59..117R}. All of these factors urge us to study the magnetosphere of Kerr BHs.
\par There are two approaches on the study of BH magnetospheres. One involves performing time-dependent General Relativistic Magnetohydrodynamic (GRMHD) simulations, where the state-of-the-art includes powerful tools such as the \texttt{BHAC} \citep{Porth_2017} and \texttt{KHARMA} \citep{Prather_2025} codes, which resolve the system dynamics utilizing a finite grid. While such works are very successful in describing eruptive and dynamical effects, they require numerical maneuvers which can potentially limit their physical accuracy, such as the necessity of introducing artificial mass contributions via the so-called density floors \citep{Porth_2019, doubleblandford}. The other approach lies in the so-called General Relativistic Force-Free Electrodynamics (GRFFE) regime. Though it obviously lacks the ability to describe phenomena governed by extreme electromagnetic forces, the regime is reasonable when examining steady states, as they are expected to be governed by a minimum of the electromagnetic (EM) energy, or equivalently a vanishing Lorentz force \citep{McKinney_2006}. One caveat acknowledged by the theory is the existence of current sheets, which are by definition dissipative and not force-free. Recent works, however, have begun to address this aspect as well \citep{Kim_2024}, further motivating the study of BH magnetospheres in the GRFFE regime.
\par The starting point for solutions to systems such as the BH magnetosphere within GRFFE is considered to be the pulsar equation solution by \cite{CKF99}. \cite{Uzdensky_2005} utilized their algorithm to obtain the closed field lines solution on the BH magnetosphere, implying that a similar scheme could potentially be constructed for the open field lines, though pointing out such a procedure would be computationally challenging. Nearly a decade later, \cite{CPK13} managed to obtain the so-called monopole solution, largely resembling Michel's split monopole \citep{Michel82}, which is an exact solution on a Schwarzschild spacetime. \cite{Nathanail_2014} managed to produce a wider range of solutions. In particular, they extended the framework to include more collimated configurations, and provided estimations regarding the emitted power of such a system. However, their algorithm involved resolving the governing equation in 3 separate regions and iteratively adjusting their boundaries by applying a pressure balance condition, until convergence was met. Such a procedure is computationally challenging, and a solution could only be obtained for very limited values of the spin parameter $a$. The authors acknowledged that, due to the inner critical light surface approaching the Event Horizon (EH) for small values of the spin parameter $a$, their method could not reproduce the solution for $a<0.9$. That is, for smaller values of $a$, the size of the individual regions on which they attempted to solve the equation on, did not allow for the precision necessary for the pressure balance condition to be met. This limitation was indicative that an alternative numerical approach, such as the Physics-Informed Machine Learning (PIML) framework, was likely to prove more efficient.
\par Physics-Informed Neural Networks (PINNs), first proposed by \cite{RPK19}, have gained popularity as an alternative method for solving Partial Differential Equations (PDEs). Their central idea is to represent the unknown solution by a neural network, which is trained by minimizing a loss function that penalizes the residuals of the governing equations (evaluated by means of automatic differentiation) together with those of the boundary conditions and any other constraints. Since the PDE is imposed pointwise on a set of collocation points, no computational mesh is required and the resulting solution is a continuous, differentiable function over the entire domain. The same formulation accommodates both forward and inverse problems and allows observational data to be incorporated alongside the physical laws, which has led to the adoption of PINNs across a broad range of scientific disciplines \citep{Karniadakis2021}. The cost of such flexibility is that, if the optimization landscape of the composite loss function is ill-conditioned, PINNs may fail to converge to the correct solution even when, in principle, the network has an adequate number of free parameters to represent it \citep{Krishnapriyan2021}. Considerable effort has therefore been devoted to improving their training, including the adaptive balancing of loss terms \citep{Wang21}, the reweighting \citep{Anagnostopoulos24} or resampling \citep{Wu_2023} of collocation points and the use of curvature-aware optimizers \citep{kiyani2026, wang2025gradient, JNINI2026119289}. Such advances have considerably widened the range of problems that PINNs can solve accurately, including demanding ones in computational astrophysics.
\par In particular, PINNs have recently been applied to solutions of pulsar magnetospheres. Similar to BHs, pulsars are compact objects, but their magnetospheres are of different topology and morphology; namely, they lack an Event Horizon and only exhibit one critical surface, known as the light cylinder. The preliminary applications of PINNs in pulsars by \citep{Urban_2025}, though not precise, highlighted their ability to smoothly cross critical surfaces, effectively bypassing the limitations of the previous algorithms. Subsequent works \citep{dimitropoulos2024pulsarmagn, Contopoulos_2024bhg, dim26} further solidified the core ideas and achieved significantly improved solutions. \cite{rigas2026adaptiveframeworkaxisymmetricpulsar} introduced adaptive elements which enriched the state-of-the-art PINN toolkit for astrophysical problems and significantly accelerated the overall procedure. The framework was subsequently generalized to provide a solution of the 3D pulsar magnetosphere \citep{rigasinprep}, while its stability and robustness even allowed for solutions in the case where dissipation is also present \citep{contopoulos2026dissipative}. These recent developments have paved the way for a precise numerical solution of the Kerr BH magnetosphere.
\par Acknowledging both the success and the limitations of the previous method, we now propose a new solution that bypasses the \cite{CKF99}-type algorithm of \cite{Nathanail_2014} and treat their results as a valuable reference solution. Our primary contributions are summarized as follows:
\begin{itemize}
    \item We propose a methodology, utilizing PINNs, that validates the solutions of \cite{Nathanail_2014}, bypassing the iterative procedure of solving in individual regions and patching up with the pressure balance condition.
    \item For the first time, we extend these solutions to virtually the entire parameter space.
    \item We make use of curvature-aware optimizers and argue on their remarkable contribution in achieving convergence to physical solutions.
    \item We perform an extensive ablation study, quantifying the significance of each element in our algorithm.
\end{itemize}
The rest of the paper is structured as follows: Section \ref{sec:2} introduces the physical problem, formalism and governing equations. Section \ref{sec:3} presents our methodology and neural architectures. We present our results in Section \ref{sec:4} and conclude in Section \ref{sec:5}.
\section{Problem Formulation}\label{sec:2}
\subsection{Governing equation}
Hereafter we adopt geometric units, that is, we set both $c$ and the gravitational constant $G$ equal to unity. The Kerr metric written in the \cite{MacDonaldThorne1982} $3+1$ formulation of Boyer-Lindquist coordinates $(t,r,\theta,\varphi)$, reads:
\begin{equation}
    \label{eq:1}
    ds^2=-\alpha^2dt^2+\varpi^2\left(d\varphi-\Omega dt\right)^2+\frac{\Sigma}{\Delta}dr^2+\Sigma d\theta^2,
\end{equation}
where the lapse function $\alpha$, the angular velocity of the Zero Angular Momentum Observer (ZAMO) $\Omega$, the cylindrical radius $\varpi$ and the functions $\Sigma$, $\Delta$, $A$ are given by
\begin{gather*}
    \alpha=\sqrt{\Delta\Sigma/A},
    \\
    \Omega=2aMr/A,
    \\
    \varpi=\sqrt{A/\Sigma}\sin\theta
    \\
    \Sigma=r^2+a^2\cos^2\theta,
    \\
    \Delta=r^2-2Mr+a^2\quad\textrm{and}
    \\
    A=\left(r^2+a^2\right)^2-a^2\Delta\sin^2\theta
\end{gather*}
The Kerr metric is singular at the Event Horizon (EH), which is a spherical surface of radius
\begin{equation}
    \label{eq:2}
    r_H=M+\sqrt{M^2-a^2}
\end{equation}
Let $\boldsymbol{e}_r$, $\boldsymbol{e}_\theta$ and $\boldsymbol{e}_\varphi$ be the spherical coordinates unit vectors in a Minkowski spacetime. As discussed in \citet{MacDonaldThorne1982}, it is instructive to define the unit vector basis
\begin{equation}
    \label{eq:3}
    \hat{\boldsymbol{e}}_r=\sqrt{\Delta/\Sigma}\boldsymbol{e}_r,\quad \hat{\boldsymbol{e}}_\theta=\sqrt{1/\Sigma}\boldsymbol{e}_\theta,\quad \hat{\boldsymbol{e}}_\varphi=\frac{\sqrt{\Sigma/A}}{\sin\theta}\boldsymbol{e}_\varphi
\end{equation}
These vectors truly serve as an orthonormal basis in the 3D ZAMO vector subspace. Moreover, given the known characteristic of ideally conducting magnetospheres, $\boldsymbol{E}\cdot\boldsymbol{B}=0$, Maxwell's equations for the electric and magnetic fields ($\boldsymbol{E}$ and $\boldsymbol{B}$ respectively) take the form
\begin{gather}\label{eq:4}
    \notag \nabla\cdot \boldsymbol{E}=4\pi \rho_e
    \\ \notag \nabla\cdot\boldsymbol{B}=0
    \\ \notag \nabla\times\left(\alpha\boldsymbol{B}\right)=4\pi\alpha \boldsymbol{J}
    \\ \nabla\times\left(\alpha\boldsymbol{E}\right)=0,
\end{gather}
where the electric charge density $\rho_e$ and electric current density $\boldsymbol{J}$ are also connected to the fields through the force-free condition
\begin{equation}
    \label{eq:5}
    \rho_e\boldsymbol{E}+\boldsymbol{J}\times\boldsymbol{B}=0
\end{equation}
The electric and magnetic fields themselves can be expressed with respect to the magnetic flux function $\Psi$, the magnetic field lines' ``angular velocity'' $\omega(\Psi)$ and the poloidal electric current $I(\Psi)$\footnote{The reason $\Psi$, $\omega$ and $I$ can be expressed as functions of one another is that they are all integrals.} as
\begin{equation}\label{eq:6}
    \boldsymbol{E}=\frac{\Omega-\omega}{\alpha\sqrt{\Sigma}}\left[\sqrt{\Delta}\partial_r\Psi\hat{\boldsymbol{e}}_r+\partial_\theta\Psi\hat{\boldsymbol{e}}_\theta\right],
\end{equation}
\begin{equation}\label{eq:7}
    \boldsymbol{B}=\frac{1}{\sqrt{A}\sin\theta}\left[\partial_\theta\Psi\hat{\boldsymbol{e}}_r-\sqrt{\Delta}\partial_r\Psi\hat{\boldsymbol{e}}_\theta+\frac{2I\sqrt{\Sigma}}{\alpha}\hat{\boldsymbol{e}}_\varphi\right],
\end{equation}
where we have adopted the notation $\partial_\bullet:=\partial/\partial\, \bullet$. Upon substituting the forms given in Eqs. \eqref{eq:6}, \eqref{eq:7}, Eq. \eqref{eq:5} can be rewritten into the form known as the General Relativistic Force-Free Grad-Shafranov equation:
\begin{align}\label{eq:8}
     \notag & \left[\partial_r^2\Psi+\frac{1}{\Delta}\partial_\theta^2+\left(\frac{\partial_rA}{A}-\frac{\partial_r\Sigma}{\Sigma}\right)\partial_r\Psi-\frac{\cot\theta}{\Delta}\partial_\theta\Psi\right]\cdot
    \Bigg[1-
     \frac{2Mr}{\Sigma}+\frac{4Ma\omega r\sin^2\theta}{\Sigma}-\frac{\omega^2A\sin^2\theta}{\Sigma}\Bigg]+\bigg(\frac{2Mr}{\Sigma}-
    \\ \notag & \frac{4Ma\omega r\sin^2\theta}{\Sigma}\bigg)\left(\frac{\partial_rA}{A}-\frac{1}{r}\right)\partial_r\Psi+\left(\frac{\partial_r\Sigma}{\Sigma}-\frac{\partial_rA}{A}\right)\partial_r\Psi-
     \left(2\cot\theta+\frac{\partial_\theta A}{A}-\frac{\partial_\theta\Sigma}{\Sigma}\right)\omega A\left(\omega-2\Omega\right)\frac{\partial_\theta\Psi\sin^2\theta}{\Delta\Sigma}
    \\ & - 2\omega\Omega\varpi^2\frac{\partial_\theta\Psi}{\Delta}\frac{\partial_\theta A}{A}+2Mr\partial_\theta\Sigma\frac{\partial_\theta\Psi}{\Delta\Sigma^2}-
     \frac{\omega'A\sin^2\theta}{\Sigma}\left(\omega-\Omega\right)\left(\left(\partial_r\Psi\right)^2+\frac{(\partial_\theta\Psi)^2}{\Delta}\right)=-\frac{4\Sigma}{\Delta}II',
\end{align}
where the primes denote differentiation with respect to the argument $\Psi$. Eq. \eqref{eq:8} is characterized by two critical surfaces, given by the vanishing of the term which multiplies the second order derivatives. Upon simple calculations, this yields
\begin{equation}
    \label{eq:9}
    \alpha^{-1}\left(\omega-\Omega\right)\varpi=\pm 1.
\end{equation}
These critical surfaces are known as the \textit{light surfaces}. The \textit{ergosphere} boundary static limit corresponds to the surface where a static observer ($\Omega = 0$) can no longer remain stationary relative to infinity due to frame-dragging, and is given by
\begin{equation}
    \label{eq:10}
    r=M+\sqrt{M^2-a^2\cos^2\theta}
\end{equation}
The GRFFE Grad-Shafranov equation, along with the requirement that the solution passes through both critical light surfaces, form a system with a unique solution for $\Psi$, $\omega$ and $I$.
\par The so-called \textit{Znajek condition} at the EH \citep{Znajek}, also known in this context as the ``inner infinity'' reads:
\begin{equation}
    \label{eq:11}
    I(\Psi)=-0.5\left(\Omega_{\textrm{BH}}-\omega\right)\frac{\sqrt{A}}{\Sigma}\sin\theta\partial_\theta\Psi
\end{equation}
and essentially constitutes the limit of Eq. \eqref{eq:7} as $r$ approaches the event horizon, $r_H=M+\sqrt{M^2-a^2}$. In that sense, it is not expected to provide additional information. This has already been noted by \cite{Nathanail_2014}. We stress however that this fact does not guarantee Eq. \eqref{eq:11} being of no use for the PINN. It can very well secure faster convergence, since it constitutes a physical equivalent to the PDE in the computationally challenging EH, yet is significantly simpler from a numerical perspective. A similar Znajek condition can be derived for the ``outer infinity'' ($r\rightarrow\infty$), namely
\begin{equation}
    \label{eq:12}
    I(\Psi)=-0.5\omega(\Psi)\sin\theta\partial_\theta\Psi
\end{equation}
\subsection{Configurations}
Concerning an isolated Kerr BH, that is, without the presence of any external electromagnetic field or massive object, two physical scenarios exhibit noteworthiness; the case of a magnetic field filling the entire space, and the case of a more collimated flow. In particular, we examine two configurations. Those include the split monopole and the paraboloidal configurations, both first discussed by \cite{BlandfordZnajek77}. We only consider axisymmetric magnetospheres, namely $\partial_\varphi=0$.
\subsubsection{Split monopole}
The split monopole solution $\Psi=1-\cos\theta$ was proposed by \cite{Michel82}. It is an exact solution in a Schwarzschild spacetime, a special case of which is the flat spacetime. The perturbative analysis of \cite{BlandfordZnajek77} ensured the stability of the solution in the slowly rotating regime. Both \cite{CPK13} and \cite{Nathanail_2014} managed to obtain solutions that closely resembled the split monopole. It is thus justified to search for such a solution over the entire parameter space. A split monopole-like configuration is characterized by the boundary conditions
\begin{equation}\label{eq:13}
    \partial_r\Psi\big|_{r\rightarrow\infty}=0, \qquad \Psi(r,\theta=0)=0,\qquad \Psi(r,\theta=\pi/2)=\Psi_0.
\end{equation}
Here, $\Psi_0$ is an arbitrary normalization constant, which we set equal to unity.
\subsubsection{Paraboloidal}
The paraboloidal configuration was examined by \cite{TNM10} and is characterized by the solution $\Psi=\Psi_0\left(\frac{r+r_0}{r_H+r_0}\right)^\nu (1-\cos\theta)$. Here, $r_0$ and $\nu$ are shape parameters. In particular, the smaller $r_0$ becomes, the more collimated the boundary. The split monopole is a special case of this solution for $r_0\rightarrow\infty$, $\nu=0$. The paraboloidal configuration is characterized by the boundary conditions
\begin{equation}\label{eq:14}
    \Psi(r,\theta=0)=0,\quad \Psi(r,\theta>\theta_{\textrm{wall}})=\Psi_0,\quad \partial_r\Psi(r,\theta<\theta_{\textrm{wall}})\big|_{r\rightarrow\infty}=0,\quad\text{where}\quad1-\cos\theta_{\textrm{wall}}=\left(\frac{r+r_0}{r_H+r_0}\right)^{-\nu}
\end{equation}
\subsection{Compactified coordinates}
It is instructive to perform a certain pre-processing of the PDE to compactify both the inner and outer infinities. In that manner, we introduce the compactified coordinate $u=(r-r_H)/r$ (thus, $u\in(0,1)$ for $r\in(r_H,\infty)$) and $\mu=\cos\theta$. Using these coordinates, we rewrite the GRFFE Grad-Shafranov equation as
\begin{align}\label{eq:15}
	& \bigg\{ \frac{(1-u)^4}{r_H^2}\partial_{uu}\Psi + \frac{1-\mu^2}{\Delta}\partial_{\mu\mu}\Psi + \frac{(1-u)^3}{r_H^2}\left[ (1-u)\left(\frac{\partial_{u}A}{A} - \frac{\partial_{u}\Sigma}{\Sigma}\right) - 2 \right]\partial_{u}\Psi \bigg\} \cdot \bigg[ 1 - \frac{2Mr_H}{\Sigma(1-u)} + 
	\\ \notag & \frac{4M a \omega r_H (1-\mu^2)}{\Sigma(1-u)} - \frac{\omega^2 A (1-\mu^2)}{\Sigma} \bigg] + \frac{(1-u)^2}{r_H} \bigg[ \left( \frac{2M}{\Sigma} - \frac{4Ma\omega(1-\mu^2)}{\Sigma} \right) \left( (1-u)\frac{\partial_{u}A}{A} - 1 \right) + 
	\\ \notag & \frac{(1-u)^2}{r_H}\left( \frac{\partial_{u}\Sigma}{\Sigma} - \frac{\partial_{u}A}{A} \right) \bigg] \Psi_{,u} + \frac{1-\mu^2}{\Delta\Sigma} \bigg\{ \omega A (\omega - 2\Omega) \left[ 2\mu - (1-\mu^2)\left(\frac{\partial_\mu A}{A} - \frac{\partial_\mu\Sigma}{\Sigma}\right) \right] - 2\omega\Omega\varpi^2 \Sigma \frac{\partial_\mu A}{A} 
	\\ \notag & + \frac{2Mr_H}{\Sigma(1-u)}\partial_\mu\Sigma \bigg\} \partial_\mu\Psi - \frac{\omega' A (1-\mu^2)}{\Sigma} (\omega - \Omega) \left[ \frac{(1-u)^4}{r_H^2}(\partial_u\Psi)^2 + \frac{1-\mu^2}{\Delta}(\partial_\mu\Psi)^2 \right] = -\frac{4\Sigma}{\Delta} I I'
\end{align}
A subsequent advantage exhibited by this formulation was the enhancement of numerical calculations. In particular, uniformly sampling collocation points across $u$ and $\mu$ creates an excess near the horizon and equator, as opposed to larger distances and angles near the axis of rotation. This is due to both $u=(r-r_H)/r$ and $\mu=\cos\theta$ being non-linear functions of $r$ and $\theta$ respectively. This abundance of collocation points in small radii was especially important, as the region between the EH and the ILS is too narrow to be sufficiently covered with a uniform sampling in $r$ and $\theta$.
\section{Methodology}\label{sec:3}
We may now proceed to discussing the methodological details of our work. Firstly, we briefly overview some key elements of PINNs in general. We then present the various optimization schemes that were tested. Subsequently, we provide a detailed description of the implementation of these numerical tools in our framework.
\subsection{Physics-Informed Neural Networks}
To solve the GRFFE Grad-Shafranov equation \eqref{eq:8}, we employ the PINN framework originally introduced by \cite{RPK19}. A general PDE boundary problem lies in identifying a function $\boldsymbol{f}$ such that
\begin{equation}
	\label{eq:16}
	\hat{\mathcal{D}}\boldsymbol{f}(\boldsymbol{x})=0,\quad\boldsymbol{x}\in\mathfrak{X},
\end{equation}
where $\hat{\mathcal{D}}$ is in general some nonlinear differential operator, and $\boldsymbol{x}$ is a vector variable defined in the vector space $\mathfrak{X}$. The PINN framework proposes approximating $\boldsymbol{f}$ by a neural network $\mathcal{N}(\boldsymbol{x};\boldsymbol{\vartheta})$, where $\boldsymbol{\vartheta}$ represents the set of the network's trainable parameters. This core idea is architecture-agnostic.
\par We define the PDE residual as
\begin{equation}\label{eq:17}
	\mathcal{R}_{\textrm{PDE}}\left(\boldsymbol{x}\right):=\hat{\mathcal{D}}\left(\mathcal{N}(\boldsymbol{x};\boldsymbol{\vartheta})\right)
\end{equation}
In addition to the governing equation, we consider $K$ physical constraints, including boundary conditions, with each constraint associated with a specific residual function $\mathcal{R}_i(\boldsymbol{x})$ for $i=1,...,K$. The neural network is then trained to minimize the total loss function, $\mathcal{L}$, defined as the weighted sum of the MSE of these residuals:
\begin{equation}\label{eq:18}
	\mathcal{L}(\boldsymbol{\vartheta})=\lambda_{\textrm{PDE}}\mathcal{L}_{\textrm{PDE}}(\boldsymbol{\vartheta})+\sum_{i=1}^K\lambda_i\mathcal{L}_i(\boldsymbol{\vartheta}),\qquad\mathcal{L}_{\textrm{PDE}}(\boldsymbol{\vartheta})=\frac{1}{N_{\textrm{PDE}}}\sum_{j=1}^{N_{\textrm{PDE}}}\left|\mathcal{R}_{\textrm{PDE}}(\boldsymbol{x}_{\textrm{PDE},j})\right|^2,\qquad \mathcal{L}_i(\boldsymbol{\vartheta})=\frac{1}{N_i}\sum_{j=1}^{N_i}\left|\mathcal{R}_i(\boldsymbol{x}_{i,j})\right|^2,
\end{equation}
where $N_{\rm PDE}$ is the number of collocation points sampled within the domain to impose the PDE, and $N_i$ is the number of collocation points utilized to impose the $i$-th physical constraint.
\subsection{Optimization}
We now overview the optimization methods that will be relevant to our study. These can be grouped in two main categories, namely first-order optimizers, a renowned instance being the Adam optimizer \citep{adam}, and curvature-aware optimizers, of which we focus on the SSBroyden and SSBFGS instances of the self-scaled quasi-Newton optimizers \citep{kiyani2026, JNINI2026119289}.
\subsubsection{First-order optimization}
As stated above, the PDE solution $\boldsymbol{f}(x)$ is approximated with a neural network, $\mathcal{N}(\boldsymbol{x};\boldsymbol{\vartheta})$. The parameters $\boldsymbol{\vartheta}$ of this neural network are iteratively updated, and the update rule is decided by the optimizer. The simplest possible gradient descent scheme is
\begin{equation}
	\label{eq:19}
	\boldsymbol{\vartheta}\longrightarrow \boldsymbol{\vartheta}-\eta\nabla\mathcal{L}(\boldsymbol{\vartheta}),
\end{equation}
where $\eta$ denotes the learning rate. It is worth noting here that Eq. \eqref{eq:19} disregards any information about the curvature of the loss function. The Adam optimizer \citep{adam} is an instance of stochastic optimization based on the above update rule, which nevertheless also includes information from the first two moments of the gradient distribution. Let these be $m_t$ and $v_t$ respectively. Upon defining the decay rates $\beta_1$, $\beta_2\in[0,1)$, as well as $\hat{m}_t=m_k/(1-\beta_1^k)$, $\hat{v}_k=v_k/(1-\beta_2^k)$, the Adam update rule reads:
\begin{equation}
	\label{eq:20}
	\boldsymbol{\vartheta}_{k+1}=\boldsymbol{\vartheta}-\eta\frac{\hat{m}_k}{\sqrt{\hat{v}_k}+\epsilon},\qquad m_k=\beta_1m_{k-1}+(1-\beta_1)g_k,\qquad v_k=\beta_2v_{k-1}+(1-\beta_2)g_k^2
\end{equation}
where $g_k=\nabla\mathcal{L}(\boldsymbol{\vartheta})$ at the $k$-th iteration. and $\epsilon$ is a small constant included for numerical stability.
\par Since the introduction of PINNs, Adam has been a widely popular optimizer choice as a robust and evidently successful approach. However, recent studies have indicated that curvature-aware optimizers can frequently prove more effective for PINN training than standard first-order optimizers \citep{kiyani2026, wang2025gradient, JNINI2026119289}.
\subsubsection{Curvature-aware optimization}
Within the category of curvature-aware optimizers, our work focuses on self-scaled quasi-Newton methods; that is, algorithms which dynamically rescale the update to the inverse Hessian approximation based on historical gradient information, which often enhances convergence and stability, particularly for challenging, non-convex optimization landscapes. The Broyden family of updates is an instance of such an optimization scheme; it is characterized by the general formula:
\begin{equation}\label{eq:21}
	\mathbf{B}_{k+1} = \mathbf{B}_k - \frac{\mathbf{B}_k \mathbf{s}_k \mathbf{s}_k^\top \mathbf{B}_k}{\mathbf{s}_k^\top \mathbf{B}_k \mathbf{s}_k} + \frac{\mathbf{y}_k \mathbf{y}_k^\top}{\mathbf{y}_k^\top \mathbf{s}_k} + \mathfrak{u}_k (\mathbf{s}_k^\top \mathbf{B}_k \mathbf{s}_k) \mathbf{w}_k \mathbf{w}_k^\top,
\end{equation}
where $\mathbf{B}_k$ is the Hessian as approximated using information from the gradients, $\mathfrak{u}_k$ is a scalar parameter that could vary between iterations, $\mathbf{s}_k=\boldsymbol{\vartheta}_{k+1}-\boldsymbol{\vartheta}_k$ and
\begin{equation*}
\mathbf{w}_k = \frac{\mathbf{y}_k}{\mathbf{y}_k^\top \mathbf{s}_k} - \frac{\mathbf{B}_k \mathbf{s}_k}{\mathbf{s}_k^\top \mathbf{B}_k \mathbf{s}_k}
\end{equation*}
In particular, we incorporate the SSBroyden optimizer, described by the iterative scheme
\begin{subequations}
	\begin{align}
		\mathbf{B}_{k+1} = \tau_k \left[ \mathbf{B}_k - \frac{\mathbf{B}_k \mathbf{s}_k \mathbf{s}_k^\top \mathbf{B}_k}{\mathbf{s}_k^\top \mathbf{B}_k \mathbf{s}_k} + \mathfrak{u}_k (\mathbf{s}_k^\top \mathbf{B}_k \mathbf{s}_k) \mathbf{w}_k \mathbf{w}_k^\top \right] + \frac{\mathbf{y}_k \mathbf{y}_k^\top}{\mathbf{y}_k^\top \mathbf{s}_k}, 
		\\
		\mathbf{H}_{k+1} = \frac{1}{\tau_k} \left[ \mathbf{H}_k - \frac{\mathbf{H}_k \mathbf{y}_k \mathbf{y}_k^\top \mathbf{H}_k}{\mathbf{y}_k^\top \mathbf{H}_k \mathbf{y}_k} + \phi_k (\mathbf{y}_k^\top \mathbf{H}_k \mathbf{y}_k) \mathbf{v}_k \mathbf{v}_k^\top \right] + \frac{\mathbf{s}_k \mathbf{s}_k^\top}{\mathbf{y}_k^\top \mathbf{s}_k},
		\\
		\textrm{where }\quad\phi_k=\frac{1-\mathfrak{u}_k}{1+\left(h_kb_k-1\right)\mathfrak{u}_k},\qquad b_k=\frac{\mathbf{s}_k^\top\mathbf{B}_k\mathbf{s}_k}{\mathbf{y}_k^\top\mathbf{s}_k},\qquad h_k=\frac{\mathbf{y}_k^\top\mathbf{H}_k\mathbf{y}_k}{\mathbf{y}_k^\top\mathbf{s}_k},\quad\textrm{and }\tau_k=\frac{1}{b_k}.
	\end{align}
\end{subequations}
One special case of this family of optimizers that is of particular interest to our study is the SSBFGS scheme, which is recovered upon setting $\mathfrak{u}_k=0$ in Eq. \eqref{eq:21}. While SSBroyden has been reported to converge somewhat faster in certain benchmark tests \citep{kiyani2026}, SSBFGS is appreciated for its low computational overhead and simplicity \citep{daryakenari2025}.
\subsection{Training framework}
Our algorithm takes advantage of recent applications of PINNs, as well as novel ideas regarding the particular physical problem. Early applications of PINNs in astrophysical problems \citep{Urban_2025} suggested the possibility of certain constraints, namely fundamental, physically motivated conditions, being encoded in the NNs as ans\"atze. Recent works have confirmed the beneficial impact of the practice \citep{rigas2026adaptiveframeworkaxisymmetricpulsar}. We implement this structure in our framework, aiming to ``hard-wire'' the corresponding loss terms in the expressions of the fields, reducing the number of loss terms, and thus the number of free hyperparameters of our framework.
\par We first treat the paraboloidal configuration, which is the most general of the two. We approximate the physical fields as
\begin{equation}\label{eq:23}
    \Psi\left(u,\mu\right)=\left(\frac{\frac{r_H}{1-u}+r_0}{r_H+r_0}\right)^\nu(1-\mu)\left((u-u_{\rm wall})\mathcal{N}_\Psi(u,\mu;\boldsymbol{\vartheta}_\Psi)+\Psi_0\right),\qquad u_{\rm wall}=\frac{1-\left(1-\mu\right)^{1/\nu}}{1-\frac{r_0(1-\mu)^{1/\nu}}{r_H+r_0}},
\end{equation}
and
\begin{equation}\label{eq:24}
	\omega(\Psi)=0.5\Omega_{\rm BH}\left(1+\Psi\mathcal{N}_\omega(\Psi;\boldsymbol{\vartheta}_\omega)\right),\qquad I(\Psi)=\Psi\mathcal{N}_I(\Psi\boldsymbol{\vartheta}_I),
\end{equation}
where $\mathcal{N}_\Psi(u,\mu;\boldsymbol{\vartheta}_\Psi)$, $\mathcal{N}_\omega(\Psi;\boldsymbol{\vartheta}_\omega)$ and $\mathcal{N}_I(\Psi;\boldsymbol{\vartheta}_I)$ are trainable neural networks. This structure closely follows the boundary conditions and numerical grid initialization implemented by \citet{Nathanail_2014}. It guarantees that $\omega(\Psi=0)=0.5\Omega_{\rm BH}$, which can be analytically derived directly from Eq. \eqref{eq:15}, as well as $I(\Psi=0)=0$ which is also recovered analytically. Moreover, the $(u-u_{\rm wall})$ factor ensures that $\Psi$ is equal to $\Psi_0$ at the paraboloidal boundary.
\par Subsequently, we treat the monopole configuration. Given that its geometry is retrieved as a limit of the paraboloidal configuration for $r_0\rightarrow\infty$, $\nu\rightarrow 0$, but neither of these can be explicitly set ($r_0$ due to being an infinity limit and $\nu$ due to its presence as a denominator in the $u_{\rm wall}$ expression), it is treated as a special case of the previous, namely with $r_0=10^3$ and $\nu=10^{-1}$. The exact values were empirically decided and confirmed to be adequate; setting $r_0\sim10^4$ and $\nu\sim10^{-2}$ showed nearly identical results. At this point, it can be inferred that the envelope factor $\left[r_H/(1-u)+r_0\right]^{\nu}/\left[r_H+r_0\right]^{\nu}$ is essentially unity and can be excluded. Based on these arguments, the $\Psi$ ansatz in the monopole configuration reads:
\begin{equation}\label{eq:25}
	\Psi\left(u,\mu\right)=(1-\mu)\left((u-u_{\rm wall})\mu\mathcal{N}_\Psi+\Psi_0\right),\qquad u_{\rm wall}=\frac{1-\left(1-\mu\right)^{1/\nu}}{1-\frac{r_0(1-\mu)^{1/\nu}}{r_H+r_0}},
\end{equation}
while the $\omega$ and $I$ expressions are identical to those in Eq. \eqref{eq:24}. At this point, it is vital to note that, even in the monopole scenario, $\Psi$ depends on the paraboloidal parameters $r_0$ and $\nu$ through $u_{\rm wall}$. In our earlier approaches we experimented with a ``purely monopole'' form of $\Psi$, namely $\Psi=\Psi_0(1-\mu)(\mu \mathcal{N}_\Psi+1)$. This proved highly unstable. The reason is related to our collocation point sampling region; due to the behaviour of Eq. \eqref{eq:15} near the vertical and horizontal axes, as well as the Event Horizon ($\mu=1$, $\mu=0$ and $u=0$ respectively) the introduction of a tolerance, $\epsilon_u$ and $\epsilon_{\mu}$ was necessary for numerical stability. Collocation point sampling was performed in the region $\left[(\epsilon_u, 1-\epsilon_u)\times(\epsilon_{\mu},1-\epsilon_{\mu})\right]$. We empirically set these tolerance parameters to $10^{-2}$ and $10^{-3}$ respectively. A ``purely monopole'' expression such as the one proposed above would never satisfy $\Psi=\Psi_0$, as $\mu$ would never be exactly equal to $1$. This absence of an absolute boundary value did not allow the networks to converge.
\par The main components of our loss function include the PDE loss term, $\mathcal{L}_{\rm PDE}$, as well as an additional term imposing the far-field conditions \eqref{eq:13}, \eqref{eq:14}, denoted as $\mathcal{L}_{\rm far}$. As discussed, the Znajek condition on the surface, Eq. \eqref{eq:11}, is expected to be automatically satisfied as it is equivalent to the PDE; given, however, the singularity of Eq. \eqref{eq:15} at the EH, it is possible that the well-behaved Znajek condition is beneficial for a more precise convergence. In that manner, we included a loss term imposing the Znajek condition at the EH, $\mathcal{L}_{\rm Znajek}$. One might also consider the Znajek condition at infinity, Eq. \eqref{eq:12}, as being potentially important. However, all of our tests suggested that this condition is automatically satisfied. We attribute this result to the nature of our compactified coordinate $u$, as well as the presence of the far-field boundary condition that sufficiently determines the solution.
\par We have also included global weight multipliers on each condition, $\lambda_{\mathrm{PDE}}$, $\lambda_{\mathrm{far}}$ and $\lambda_{\mathrm{Znajek}}$ respectively. Our loss function thus reads:
\begin{equation}
	\label{eq:26}
	\mathcal{L}=\lambda_{\mathrm{PDE}}\mathcal{L}_{\mathrm{PDE}}+\lambda_{\mathrm{far}}\mathcal{L}_{\mathrm{far}}+\lambda_{\mathrm{Znajek}}\mathcal{L}_{\mathrm{Znajek}}.
\end{equation}
This loss function can be optimized with either the Adam or SSBroyden/SSBFGS optimizer.
\par An important finding of our earlier attempts was that simultaneously training for all $\mathcal{N}_{\Psi}$, $\mathcal{N}_{\omega}$ and $\mathcal{N}_I$ proved highly unstable and challenging to achieve convergence. We thus implemented an alternative scheme, training in ``cycles''. Each cycle consists of two Phases, A and B, each of which is characterized by a number of training iterations. During Phase A, $\boldsymbol{\vartheta}_\omega$ and $\boldsymbol{\vartheta}_I$ are frozen in their current values, while $\mathcal{N}_\Psi(u,\mu;\boldsymbol{\vartheta}_\Psi)$ is trained. In Phase B, the $\boldsymbol{\vartheta}_\Psi$ parameters are frozen and $\mathcal{N}_\omega(\Psi;\boldsymbol{\vartheta}_\omega)$, $\mathcal{N}_I(\Psi;\boldsymbol{\vartheta}_I)$ are simultaneously trained. We empirically concluded that $400$ and $100$ training per-phase iterations, respectively, were adequate. Test executions with $800$ and $200$ per-phase iterations respectively yielded essentially identical results. $\mathcal{N}_\Psi$, $\mathcal{N}_\omega$ and $\mathcal{N}_I$ are constructed as Multi-Layer Percenptrons (MLPs) with a Xavier initialization \citep{glorot} and a $\tanh$ activation function. We found that the appropriate number of layers and neurons per layer depended on the optimization method, with first-order optimization generally requiring a ``wider'' and ``deeper'' network (where ``width'' and ``depth'' refer to the number of neurons per layer, and the number of layers,  respectively). The exact values will thus be presented in the next section for each individual optimization method.
\par We uniformly sampled $2^{16}$ collocation points for the PDE and $2^8$ collocation points for each boundary condition. Due to our choice of coordinates, this uniform sampling in $u$ and $\mu$ corresponds, by definition, to a denser sampling near the EH and the equator; if one was to attempt a reproduction of our solution in pure spherical or even cartesian coordinates, they might have had to incorporate a non-uniform sampling scheme.
\par We introduced a supervised pre-training phase, in an attempt to warm-start the fields in a reasonable initial form. In particular, we defined $\Psi_{\rm target}=1-\mu$ for the monopole case and $\Psi_{\rm target}=\left(\frac{\frac{r_H}{1-u}+r_0}{r_H+r_0}\right)^{\nu}$ in the paraboloidal case. $\omega_{\rm target}$ was set to $0.5\Omega_{\rm BH}$ and $I_{\rm target}$ was set to $-0.25\Omega_{\textrm{BH}}\Psi(2-\Psi)$ in both cases. We calculated residuals as $|\Psi-\Psi_{\rm target}|$, $|\omega-\omega_{\rm target}|$ and $I-I_{\rm target}$ respectively. This pre-training exactly matches the numerical grid initialization implemented by \cite{Nathanail_2014}. We empirically concluded that $30$ cycles of main training with $1,000$ iterations of supervised pre-training are sufficient for convergence. 
\section{Results}\label{sec:4}
In the present section, we aim to make a detailed analysis of our main results. These include the preliminary results utilizing first-order optimization, which we deem encouraging but inadequate given the complexity of the problem as well as the necessity for a precise solution; the results obtained by curvature-aware optimization, which we consider significantly more accurate; an extension of the known solutions founded on this scheme; and an ablation study allowing experimentation with alternate training frameworks.
\par We performed $3$ executions of the code, with different seeds, for each of the results presented below. The $\Psi$ contour plots correspond to those with the minimum final total loss value, while the graphs of $\omega$ and $I$ include the function corresponding to the minimum total loss, as well as a shaded region depicting a $\pm 1$ standard deviation $\sigma$ obtained by all $3$ seeds. This allows for a clear comparison regarding the consistency and stability of each method.
\subsection{Preliminary results}
Our first attempts focused on deriving the monopole solution. In addition to the fundamental features described in the previous section (physical ans\"atze, cyclic training, supervised pre-training and formulating the monopole configuration as a limit case of the paraboloidal one), the introduction of certain adaptive techniques assisted in achieving a solution. These techniques have been employed in past astrophysical applications by \cite{rigas2026adaptiveframeworkaxisymmetricpulsar} and include Residual-Based Attention \citep{Anagnostopoulos24} and Learning Rate Annealing \citep{Wang21}. The former involves applying adaptive weight multipliers on each collocation point's residual, such that collocation points with a higher residual at the current training iteration contribute more to the MSE. We implemented it on every training iteration, setting its hyperparameters to the defaults $\gamma=0.999$, $\eta=0.001$. The latter involves dynamically adjusting the global weights multiplying the individual loss function components, ensuring they all contribute to the total loss function minimization process. We implemented it every $3$ full cycles and set its hyperparameter $\mathcal{A}$ to the default $0.1$. A more detailed description of these methods and their effect on our first-order solution is provided in Appendix \ref{sec:A}.
Introducing these elements improved the accuracy of the solution.
\par For our first-order results, we incorporated networks of 4 layers with 64 neurons each. Experimental executions with 5 layers of 64 neurons and 4 layers of 128 neurons yielded a final loss of the same order of magnitude. We set the learning rate to an initial value of $5\cdot10^{-5}$ with a $0.9$ exponential decay over $2,000$ steps, with $1,000$ warmup steps. Greater values of the learning rate caused the network to diverge. This fact, owing to the evident complexity of the mathematical problem, also resulted in each execution requiring a computation time of several ks on our system (an NVIDIA GeForce RTX 4090).
\par
\begin{figure}[pos=htbp]
	\centering
	\includegraphics[width=0.75\linewidth]{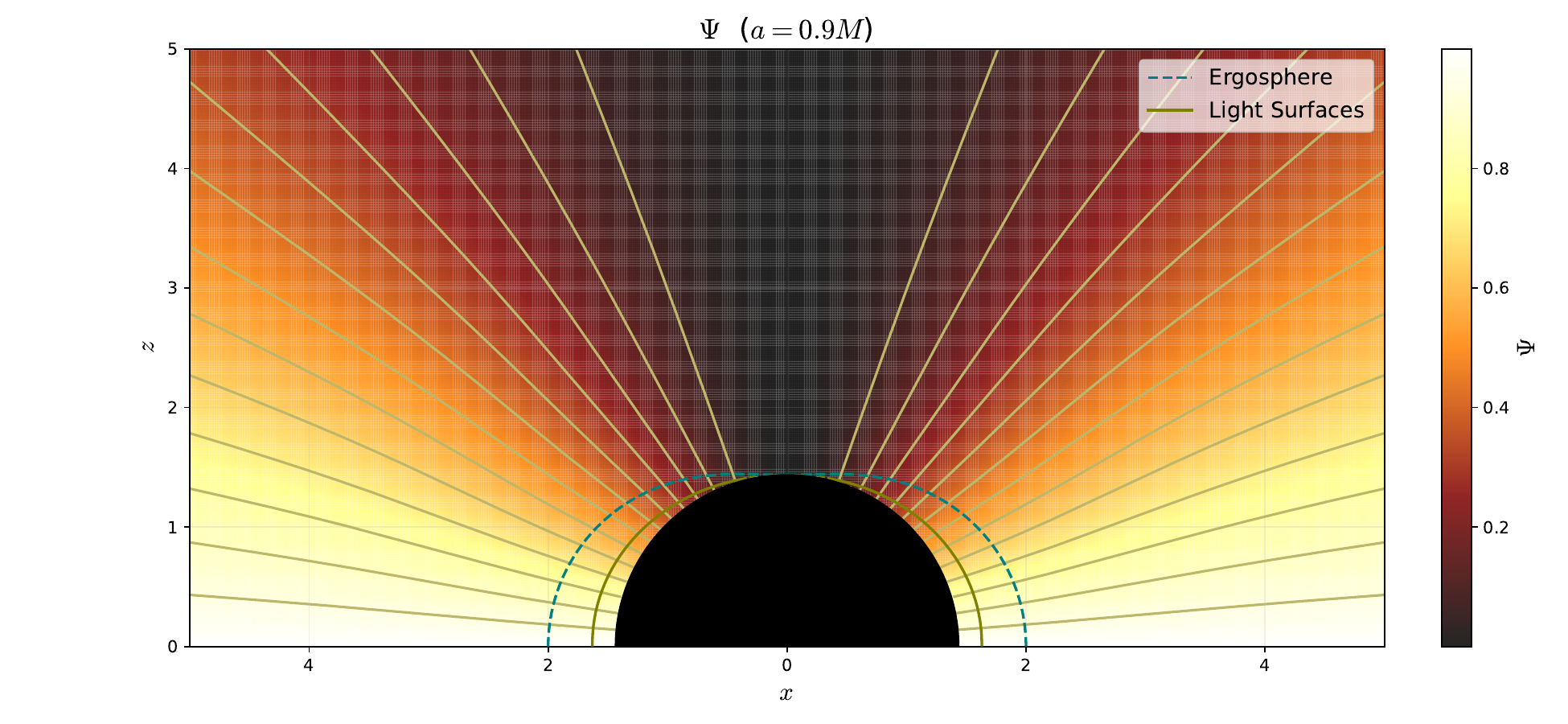}
	\includegraphics[width=0.49\linewidth]{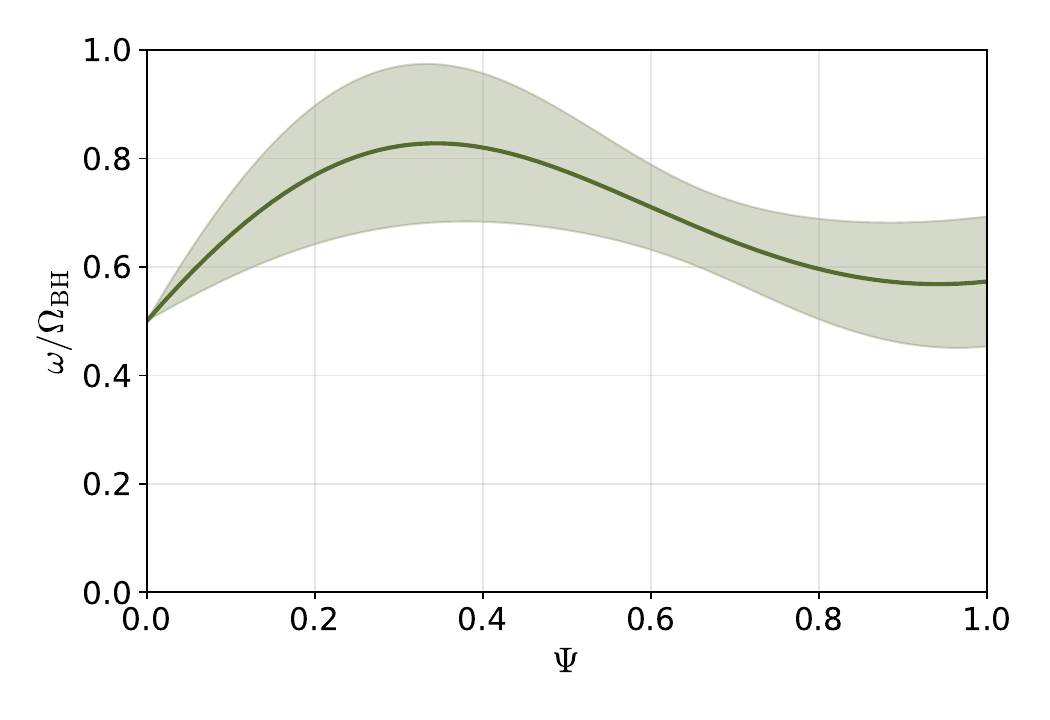}
	\includegraphics[width=0.49\linewidth]{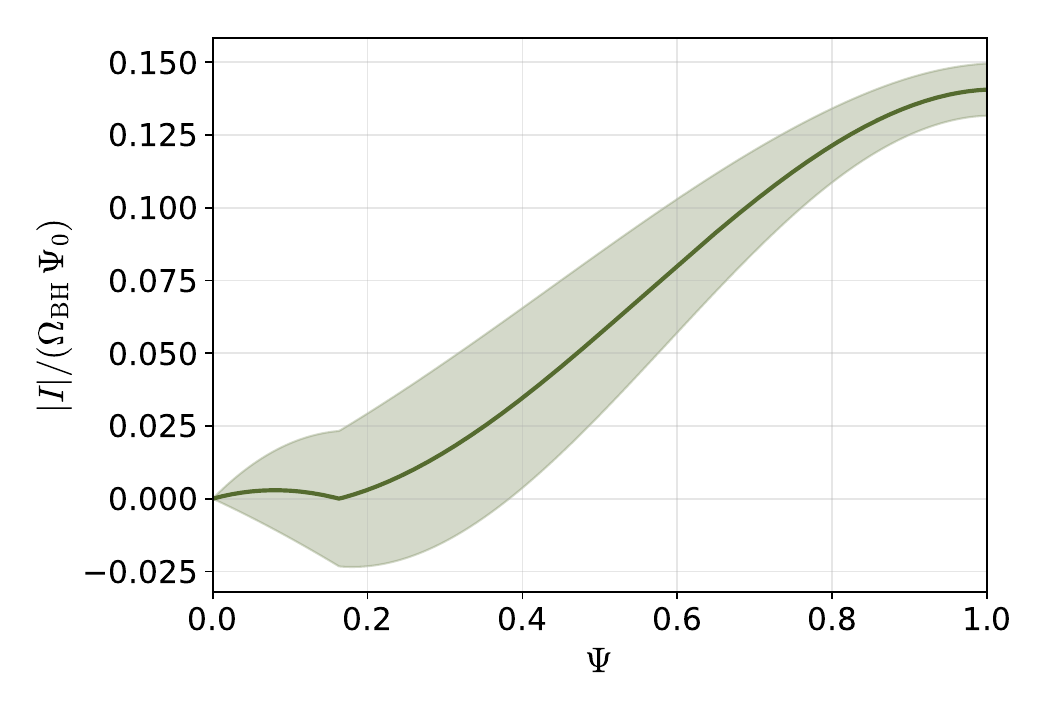}
	\caption{A representative solution utilizing first-order optimization. Top-bottom left-bottom right, $\Psi(u,\mu)$, $\omega(\Psi)$ and $I(\Psi)$ respectively. The shaded region of the bottom panels corresponds to $\pm 1\sigma$.}
	\label{fig:1}
\end{figure}

 A representative solution in the monopole configuration ($\Psi(u,\mu)$, $\omega(\Psi)$ and $I(\Psi)$) is depicted in Fig. \ref{fig:1}. The solid line presents the execution corresponding to the minimum final total loss, while the shaded region represents an area of $\pm 1$ standard deviation $\sigma$, computed by 3 independent executions. As can be inferred from the bottom panels, the individual executions converge to forms that vary significantly.
\par The minimum final total loss of the solution was $8.3\cdot 10^{-4}$, with the PDE, far-field and Znajek losses being $5.2\cdot10^{-4}$, $2.1\cdot10^{-4}$ and $6.7\cdot10^{-5}$ respectively. These values, though encouraging, are not convincing; we note for instance that the supervised pre-training itself, initializing the fields at the \citet{Michel82} solution (which can be verified not to be an exact solution of Eq. \eqref{eq:8}), yields a loss of order $\mathcal{O}(10^{-3})$. We thus deduce that, although the first-order optimizer framework managed to reproduce a relatively convincing result, the true physical solution was not reached. One evidence of the severe drawbacks it suffers from can be inferred from the $\omega$ and $I$ distributions; given the magnitude of these fields being of order $1$, the standard deviation (which, as can be inferred from the bottom panels of Fig. \ref{fig:1}, is $\mathcal{O}(10^{-1})$) is considered high and does not allow for any confident interpretation of the results. Additionally, one run except for the presented ones failed to converge. These reasons contributed to our conclusion that the first-order optimization method, despite being promising, does not yield an adequate result for the particular problem.
\subsection{Curvature-aware optimization results}
Motivated by the successful implementation of second order optimizers in an astrophysical application by \cite{rigasinprep}, we replaced our first-order optimization scheme with a curvature-aware framework. We removed the adaptive elements previously described. The global weight parameters $\lambda_{\mathrm{PDE}}$ and $\lambda_{\mathrm{far}}$ were set to $1$ and did not need to be manually or adaptively tuned throughout the training. In our fiducial configuration, $\lambda_{\mathrm{Znajek}}$ was set to $0$, accounting for the argument we already proposed that the condition should be automatically satisfied.
\par We incorporated networks of 4 layers with 32 neurons each. An experimental execution with 4 layers of 64 neurons yielded a final loss of the same order of magnitude. With a similar argument, we set both the absolute and relative tolerance hyperparameters to $10^{-13}$. The absolute value of the total loss heavily depends on the choice of configuration and physical parameters, as will be discussed in the following section, but the loss achieved by the curvature-aware optimization method consistently remains lower, with respect to the first-order method, in all physical configurations. $3$ executions for different seeds produced an average final total loss of $\left(7.2\pm 1.6\right)\cdot10^{-5}$ using the curvature-aware method, as opposed to $\left(9.2\pm6.5\right)\cdot10^{-4}$ with the first-order method. The total loss was dominated by the PDE component, with the far-field and Znajek components both being of $\mathcal{O}(10^{-7})$. The required computation time for these results with our previously presented hyperparameter choices was also significantly improved, namely $10$ to $12$ times faster than the first-order method. There were no executions that failed to converge, in contrast to our first-order approach.
\par
\begin{figure}[pos=htbp]
	\centering
	\includegraphics[width=0.75\linewidth]{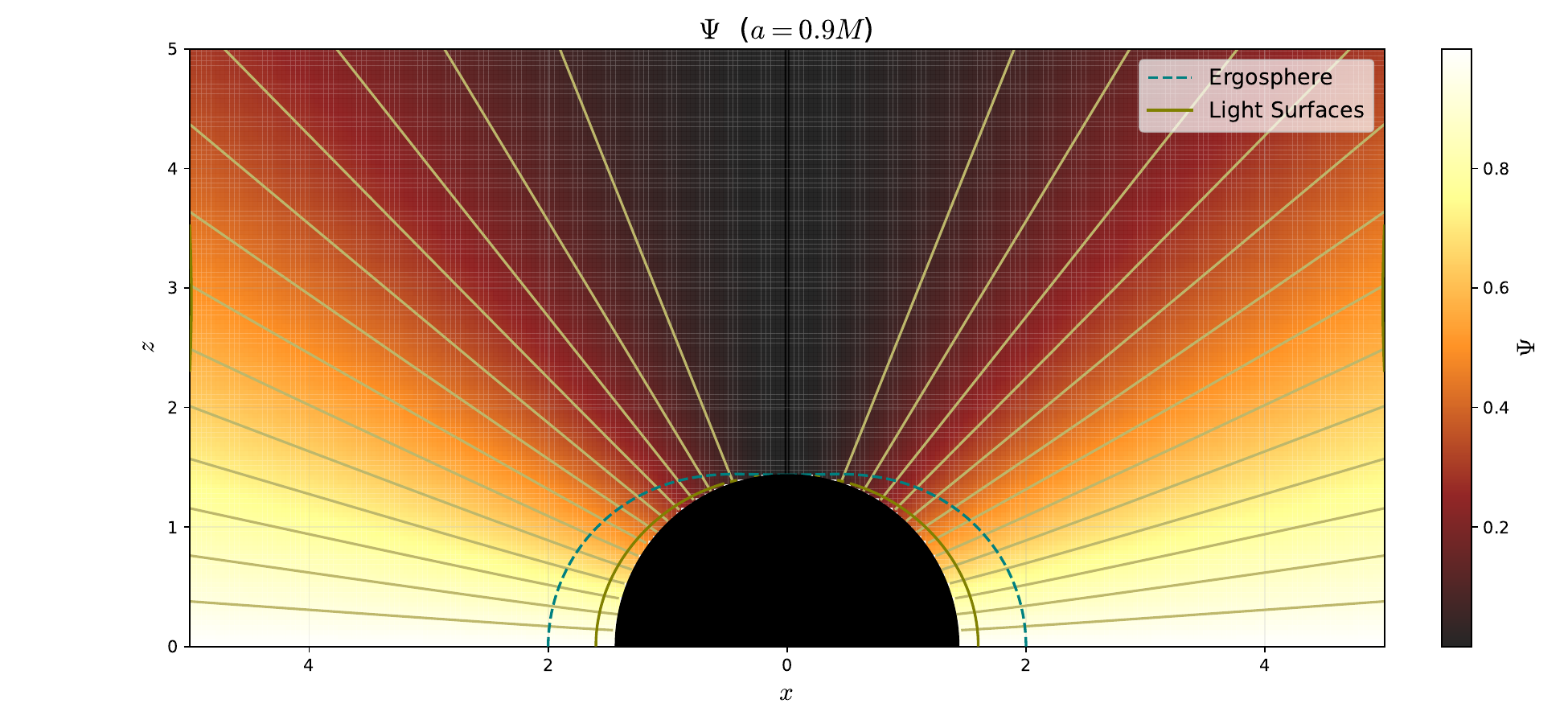}
	\\
	\includegraphics[width=0.49\linewidth]{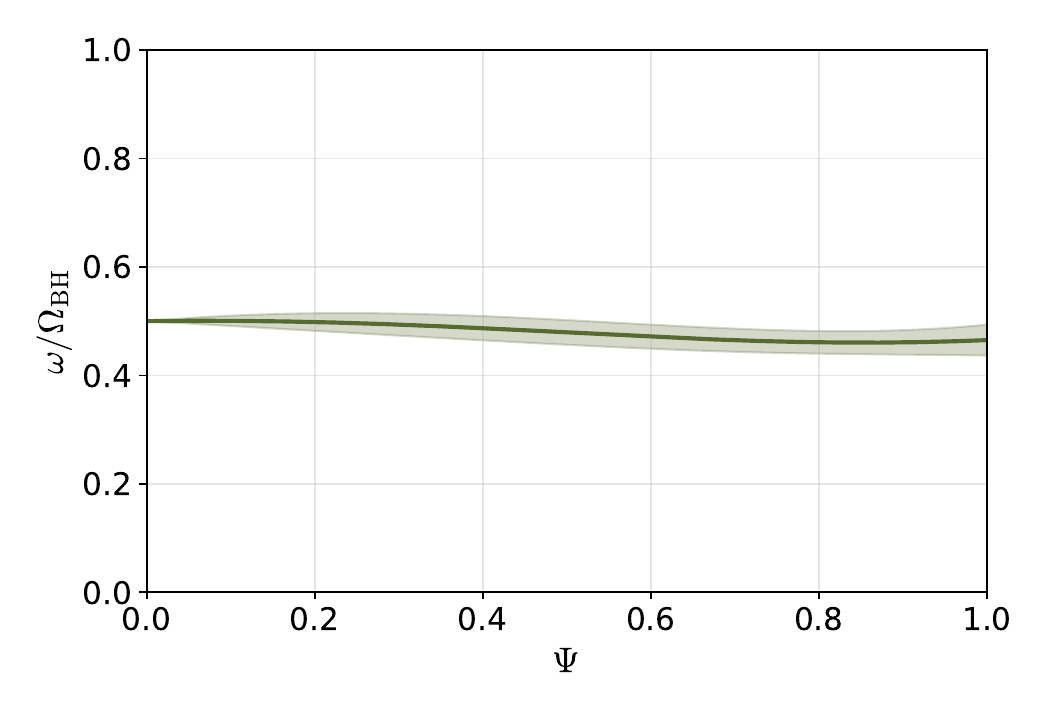}
	\includegraphics[width=0.49\linewidth]{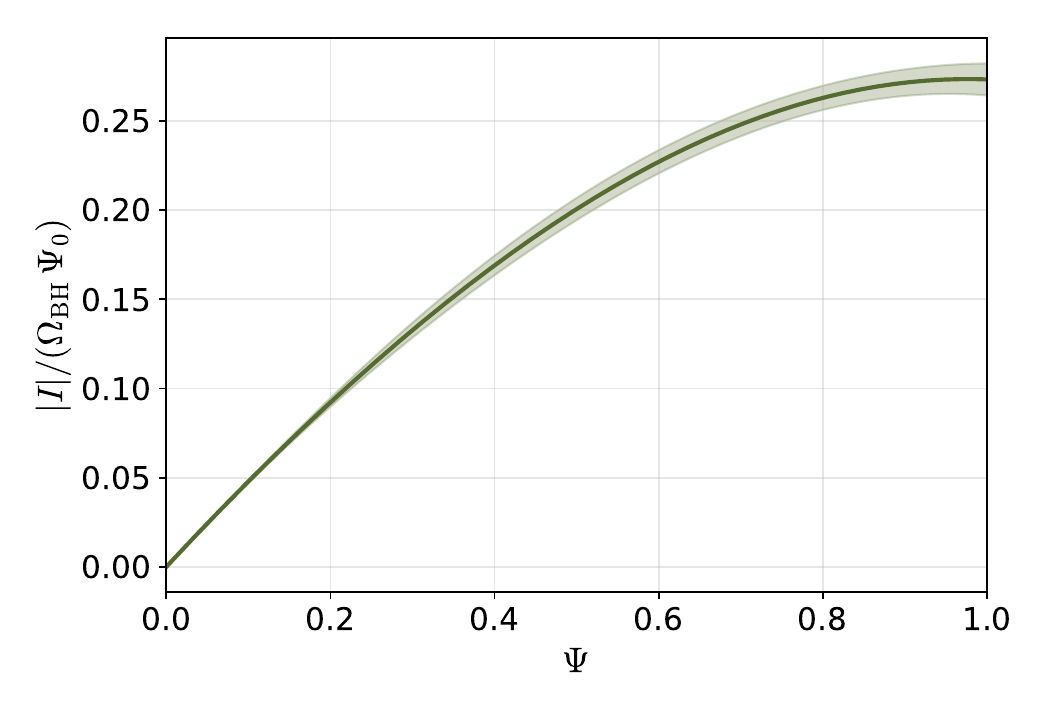}
	\caption{The solution $\Psi$ (above), $\omega$ (below left) and $I$ (below right). We note that, although the ILS lies very close to the EH, the PINN has managed to resolve the fine area between that and the ergosphere in precise detail. In the $\omega$ and $I$ plots, the solid line corresponds to the mean acquired by 3 independent runs with different seeds, with the shaded region corresponding to $1\sigma$. The solution is characterized by a total loss of $5.7\cdot10^{-5}$.}
	\label{fig:2}
\end{figure}

 A representative monopole solution ($\Psi(u,\mu)$, $\omega(\Psi)$ and $I(\Psi)$ respectively) is shown in Figure \ref{fig:2}. The top panel presents the minimum final total loss solution, while the bottom ones additionally include a shaded region of width $\pm1\sigma$. The results appear remarkably similar to those obtained by \cite{Nathanail_2014} and, most crucially, show significantly less deviation than those achieved with first-order optimization. The importance of this feature is that the solution can now be seen to only slightly deviate from the analytical \citet{Michel82} solution of the Schwarzschild spacetime, even for $a=0.9$. 
This result can be of value in several fronts. First and foremost, it indicates that PINNs are reliable in studying compact object magnetospheres, as they manage to reproduce the known solutions. Secondly, it addresses the impact of curvature-aware optimization in critical-and-singular surface problems, to the extent where one could potentially argue that such methods should be the standard in similar astrophysical, or generally physical, applications. Lastly, our method provides an algorithmic solution that does not require any particular range of the spin parameter $a$ to achieve convergence. Driven by this feature of our methodology, we now aim to apply it across the parameter space to generalize these solutions.
\subsection{Extending the known solutions}
Having acquired a framework that confidently produces solutions to the GRFFE Grad-Shafranov equation, we now utilize it to extend past works to physical configurations which were previously unresolved. This procedure is far beyond being undertaken merely for completeness; on the contrary, it is heavily motivated by observations, as several known BHs exhibit spins that span effectively the entire (0,1) range \citep[for a relevant review]{Reynolds_2021}.
\par We performed executions of the code, in the monopole configuration, for different values of the spin parameter $a$. These are presented in Table \ref{tab:1}.
\begin{table}[pos=htbp]
	\centering
	\begin{tabular}{|c|c|c|}\hline
		$a/M$ & \textbf{PDE MSE} & \textbf{Norm. PDE MSE}
		\\ \hline
		0.1 & $\left(4.4\pm 3.2\right)\cdot 10^{-7}$ &  $1.1\cdot10^{-2}$ 
		\\ \hline
		0.3 & $\left(1.6\pm 1.0\right)\cdot10^{-6}$ &  $8.0\cdot10^{-3}$
		\\ \hline
		0.5 & $\left(1.5\pm1.1\right)\cdot10^{-5}$ &  $2.4\cdot10^{-2}$
		\\ \hline
		0.7 & $\left(2.9\pm 1.9\right)\cdot10^{-5}$ &  $7.2\cdot10^{-2}$
		\\ \hline
		0.9 & $\left(7.2\pm 1.6\right)\cdot10^{-5}$ &  $2.5\cdot10^{-2}$
		\\ \hline
		0.95 & $\left(1.3\pm0.2\right)\cdot10^{-4}$ &  $2.0\cdot10^{-2}$
		\\ \hline
		0.99 & $\left(2.0\pm 0.4\right)\cdot10^{-2}$ &  $3.1\cdot10^{-2}$
		\\ \hline
	\end{tabular}
	\caption{SSBroyden tests over varying $a$. We note that the MSE (center) naturally decreases as $a$ approaches $0$. In order to account for this trend, we also report the MSE divided by the MSE achieved by the end of the pre-training phase (normalized MSE- right). All results represent medians over 3 independent executions with different seeds.}
	\label{tab:1}
\end{table}
The study essentially shows that a solution was achieved for every such value. It is nonetheless worth noting that the overall PDE MSE tends to increase at higher BH spins, ultimately leading to our solution for $a=0.99$ being of ambiguous validity. Fortunately, the very high spin regime was already precisely captured by \cite{Nathanail_2014}. The fact that our results agree for $a=0.9$ further confirms their results for higher spins. Another interesting aspect of the varying spin experiments is that, despite the absolute PDE loss generally being an increasing function of the spin, much of this behaviour is inherited directly through the property of the pre-trained solution itself being a better approximation for small values of $a$; the ratio of the absolute PDE MSE divided by the MSE achieved at the end of the pre-training phase, which we refer to as the normalized PDE MSE, occupies a significantly narrower range of values (one order of magnitude, as opposed to the absolute PDE MSE occupying a range of 5 orders of magnitude).
\par Finally, regarding the very low spin range ($a\ll 0.1$) we acknowledge that our framework becomes inefficient, namely due to the absolute loss value approaching the lower limit of standard numerical precision. However, no additional study is required in that limit since our own starting point, the Michel split monopole, is an exact solution at $a=0$. Even the perturbative study of \cite{Znajek} is a  valid approximation at that region of the parametric space.
\par We evaluate the above procedure as a potentially general framework for extending known solutions with PINNs; namely, when solutions (either analytical limits, like the Michel monopole \citep{Michel82}, perturbative analyses such as the \cite{Znajek} solution, or numerical works such as the \cite{Nathanail_2014} one) exist in specific regions of the parameter space, and PINNs can successfully reproduce them, they can be utilized to extend them in the intermediate regions.
\par
\begin{figure}[pos=htbp]
	\centering
	\includegraphics[width=0.49\linewidth]{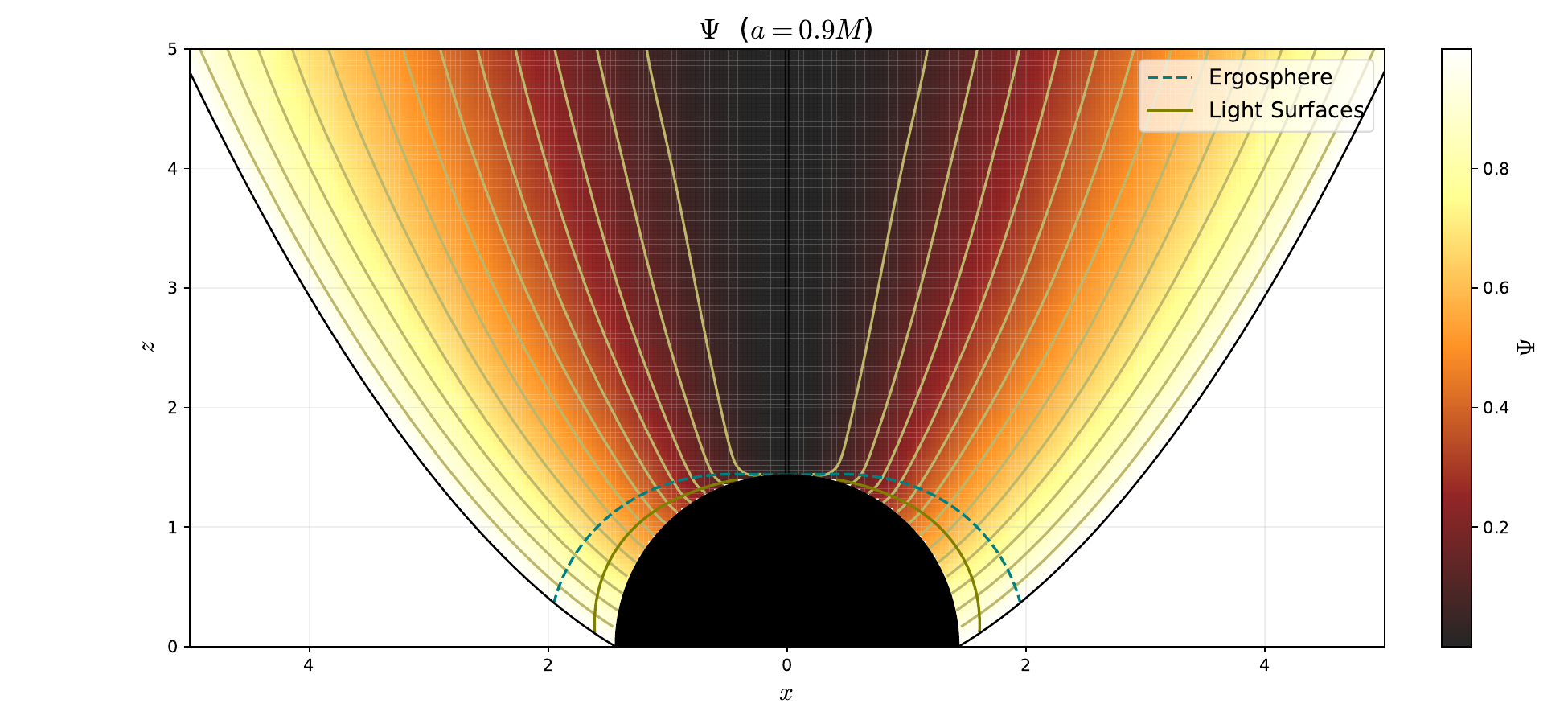}
	\includegraphics[width=0.49\linewidth]{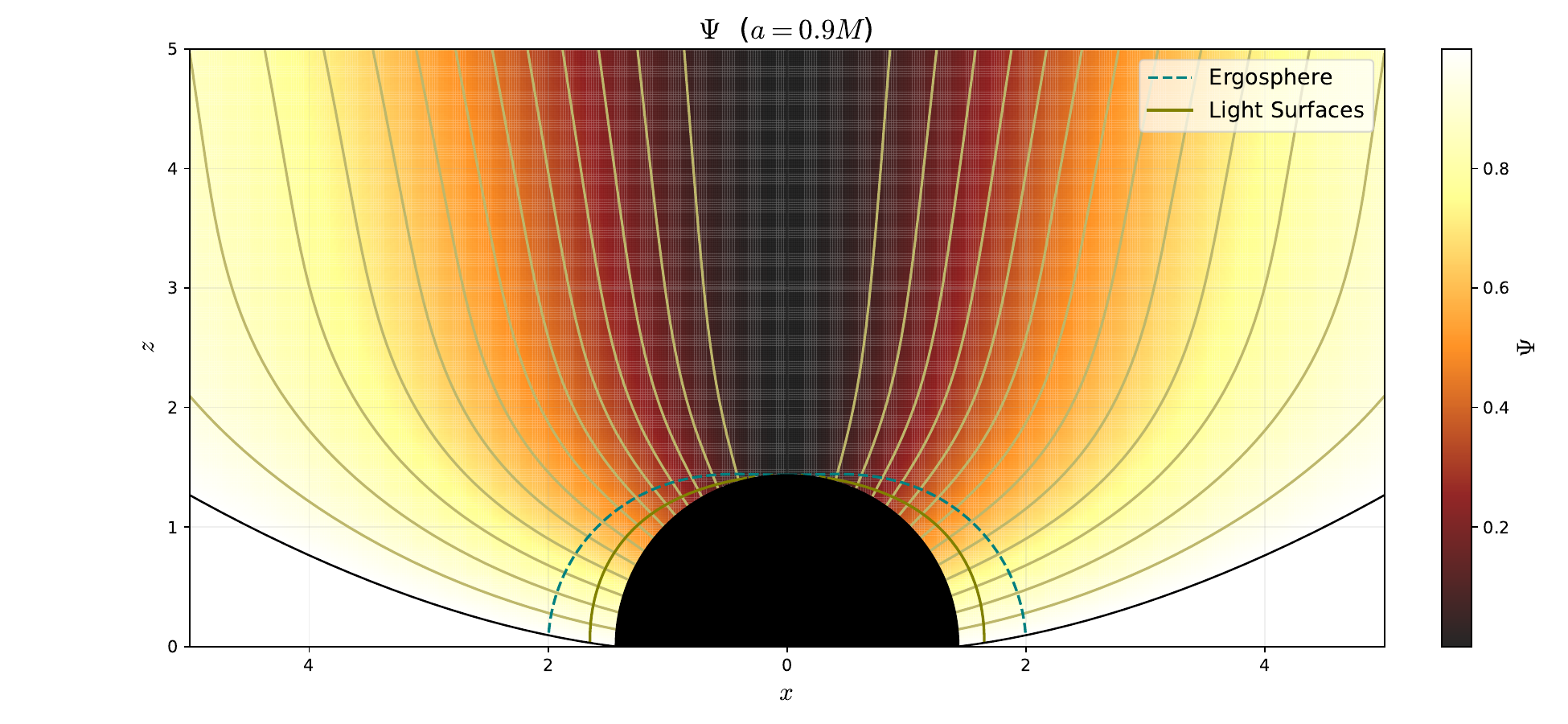}
	\includegraphics[width=0.49\linewidth]{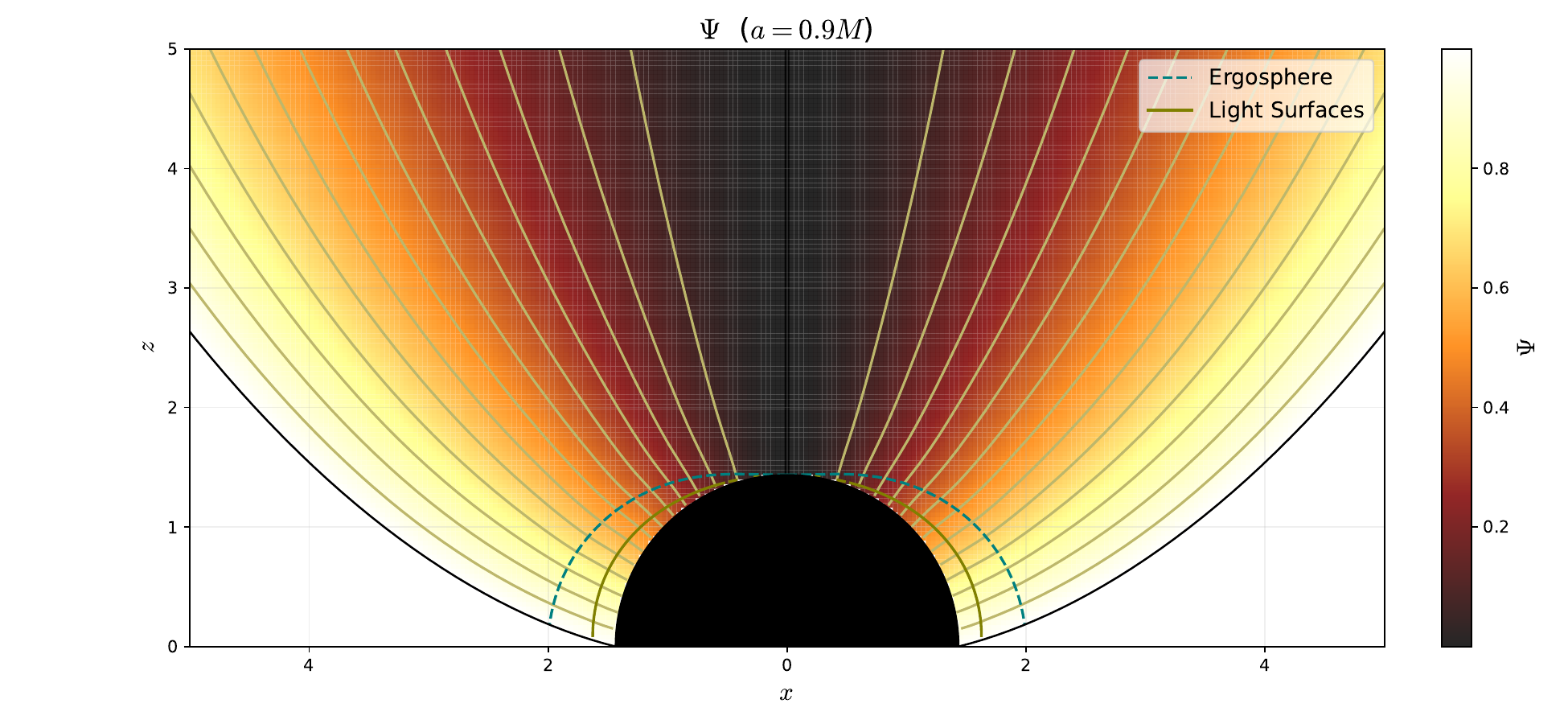}
	\includegraphics[width=0.49\linewidth]{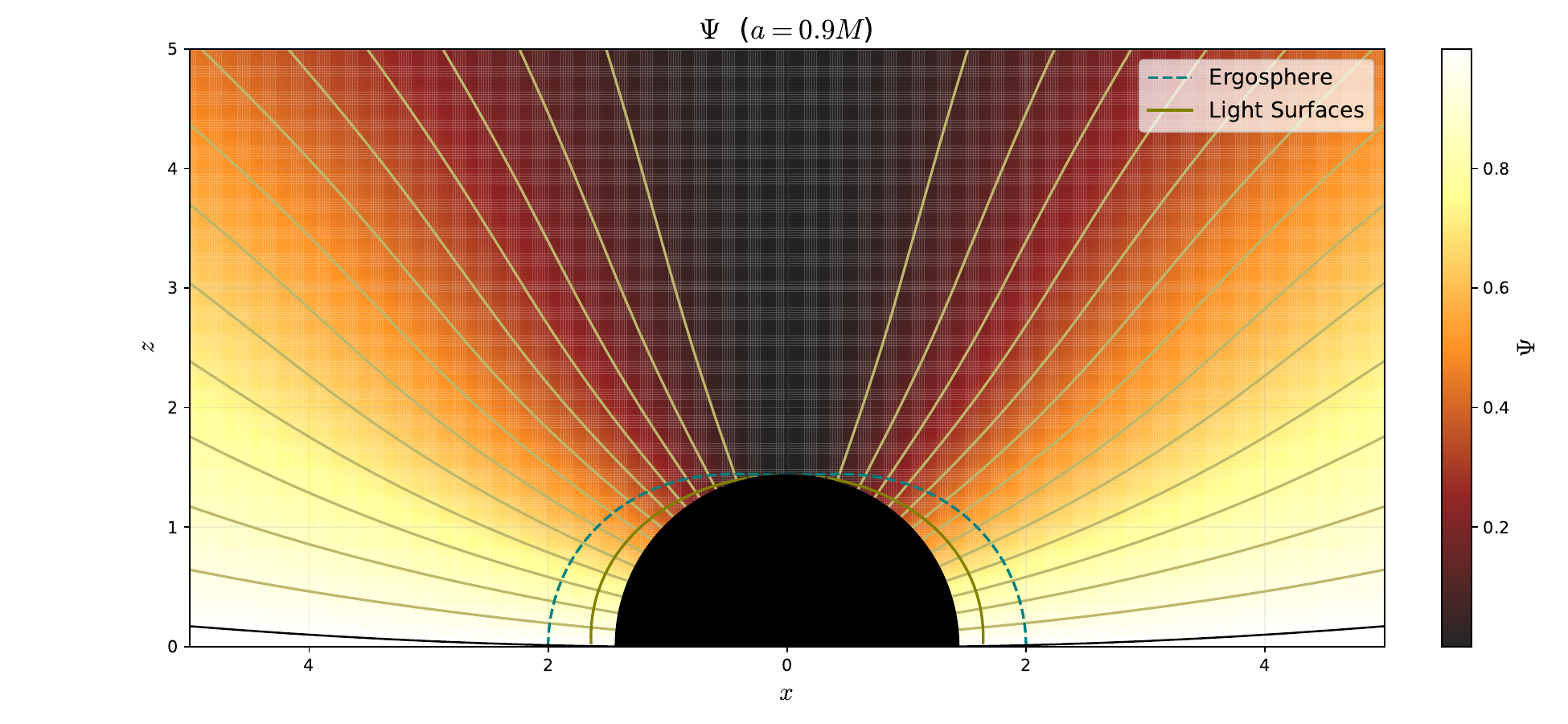}
	\caption{(From upper left, clockwise) Paraboloidal solutions for $(r_0,\nu)=(1,1)$, $(10,1)$, $(100,1)$ and $(10,2)$. The total final MSE of each of these executions is $\left(6.2\pm4.5\right)\cdot 10^{-5}$, $\left(3.6\pm0.7\right)\cdot10^{-5}$, $\left(7.7\pm3.9\right)\cdot10^{-4}$ and $\left(\pm\right)\cdot10^{-5}$ respectively.}
	\label{fig:3}
\end{figure}

 We also performed executions of the code in several paraboloidal configurations, acquiring a set of solutions that cover a wide range of shapes and collimation degrees. It is known \citep{Sauty} that compact objects, especially BHs, frequently exhibit outflows that are at times collimated (the so-called jets) and, in other occasions, not (the so-called winds). Our executions show that our framework has the ability to reproduce both non-collimated, monopole-like configurations and collimated, jet-like structures, merely through tuning the parameters of our paraboloidal solution. Figure \ref{fig:3} showcases this idea, with both decreasing $r_0$ and increasing $\nu$ leading to more collimated solutions. Setting $r_0=100$ recovers a nearly-monopole setup.
\subsection{Ablation study}
We conducted ablation tests to quantify the significance of each element of our fiducial solution. These executions were focused on parameters that affect, or can in principle affect the convergence and quality of our solution.
\par We mention in passing that the paraboloidal shape parameters, $r_0$ and $\nu$, can be freely set to any reasonable value without affecting convergence. This fact is of importance for potential astrophysical applications, as it is known \citep{2019BRA} that jets outflowing from BHs can vary significantly in the degree of collimation. For consistency, all of the ablative tests were executed in the paraboloidal configuration with $r_0=10$, $\nu=1$, and $a=0.9$.
We performed the following tests:
\begin{itemize}
	\item We compared the performance of SSBFGS and SSBroyden.
	\item We attempted to exclude the physical ans\"atze, and encode the Boundary Conditions as soft constraints through loss functions (\textsf{Ans\"atze OFF}).
	\item We attempted completely removing the supervised pre-training phase (\textsf{Pretrain OFF}) as well as replacing it with an Adam warmstart (\textsf{Pretrain }Adam).
	\item We tested our hypothesis that the Znajek condition is expected to be automatically satisfied at the EH through explicitly including it as an additional loss term (\textsf{Znajek ON}).
\end{itemize}
\par We now focus on the results of our alternate training schemes. The final total loss achieved by the SSBroyden optimizer consistently remains below that achieved by the SSBFGS optimizer, with the noteworthy exception of our ``\textsf{Pretrain} Adam'' experiment (replacing the supervised pre-training with an Adam warmstart phase), where SSBFGS manages to reduce the total loss 2 orders of magnitude below SSBroyden. The general interpretation of our experiments is as follows: the \textsf{Fiducial} experiment shows both optimizers are capable of capturing the physical solution. The \textsf{Ans\"atze OFF} experiment shows convergence is also possible to meet when replacing the hard constraints with additional loss terms, although with a 2 orders of magnitude cost on the total loss. The \textsf{Pretrain OFF} experiment showed that, in agreement to our expectations and existing literature \citep{JNINI2026119289} removing the pre-training phase altogether yields no chance of convergence whatsoever. Replacing the supervised pre-training stage with a first-order warmstart, examined in our \textsf{Pretrain} Adam experiment, produced somewhat lower, but still inadequate losses. The reason an Adam pre-training is not suitable for this particular problem is the same that drove us to second order optimization in the first place: the GRFFE Grad-Shafranov is a non-linear PDE with both singular and critical surfaces; curvature information is crucial for the optimizer, and Adam constitutes a poor warmstart. Even in our first-order optimization attempts, which we include in detail in \ref{sec:A}, a supervised pre-training was required before the Adam optimization. We also attempted a full supervised fit $\rightarrow$ Adam $\rightarrow$ curvature-aware optimization chain; the results were in essence identical to the \textsf{Pretrain} Adam experiment. Lastly, we not that explicitly requiring the Znajek condition to hold at the horizon (\textsf{Znajek ON} experiment) did not improve the results and in fact resulted in a somewhat higher total loss; the Znajek condition is satisfied automatically even without being implemented, as was expected since it is physically equivalent to the PDE at the EH, with a loss of $\mathcal{O}\left(10^{-8}\right)$.
\begin{table}[pos=htbp]
	\centering
	\begin{tabular}{|r|c|c|c|c|c|}\hline
		& Fiducial & Ans\"atze OFF & Pretrain OFF & Pretrain Adam & Znajek ON \\ \hline
		\textbf{SSBroyden MSE} & $\left(4.0\pm 3.1\right)\cdot10^{-7}$ & $\left(7.5\pm4.8\right)\cdot10^{-5}$ & $\left(1.2\pm 0.9\right)\cdot10^{-1}$ & $\left(2.2\pm1.9\right)\cdot10^{-2}$ & $ \left(4.1 \pm 0.2\right)\cdot 10^{-5}$
		\\ \hline
		\textbf{SSBFGS MSE} & $\left(1.1\pm 0.2\right)\cdot10^{-6}$ & $\left(1.0\pm0.9\right)\cdot10^{-4}$ & $\left(1.4\pm 1.3\right)\cdot 10^{-1}$ & $\left(7.8\pm4.5\right)\cdot10^{-4}$ & $\left(5.4 \pm 1.4\right)\cdot 10^{-5}$ \\ \hline
	\end{tabular}
	\caption{Tests of MSE using SSBroyden (1st row) and SSBFGS (2nd row) for the 2 optimizers over varying pre-training, models ans\"atze and Znajek condition. All results represent the total MSE mean $\pm$ 1 standard deviation over 3 independent executions with different seeds.}
	\label{tab:2}
\end{table}
\section{Conclusions}\label{sec:5}
We solved the GRFFE Grad-Shafranov equation that describes steady-state, axisymmetric BH magnetospheres. Our framework, inspired by the original PINN solutions by \cite{dim26} and the later reformulations of \cite{rigas2026adaptiveframeworkaxisymmetricpulsar}, took advantage of the PINNs' property of crossing critical surfaces without discontinuities and once again highlights their importance in problems with critical surfaces. For the first time, this property enabled the solution of a problem with multiple critical surfaces, significantly extending the solutions of \cite{Nathanail_2014}. Moreover, curvature-aware optimization proved crucial for the acquisition of a precise solution. Following \cite{rigasinprep}, we implemented optimizers of the self-scaled Broyden family and acquired a physical solution, where the traditional techniques failed and first-order optimization struggled to converge.
\par Extending the \cite{Nathanail_2014} solutions to virtually the entire parameter space was also vital from a purely astrophysical perspective, as there exist cases of astrophysical BHs estimated to be in either regime; e.g. $\rm SgrA^*$ with an estimated spin $a\approx 0.93$ \citep{daly2023newblackholespin} and M87 where estimates vary, but go as high as $0.90$ in certain studies \citep{2020MNRAS} and as low as $0.4-0.5$ in others \citep{Garofalo_2020}.
\par Our results suggest that PINNs, and particular curvature-aware frameworks, can potentially resolve more astrophysical problems characterized by elliptic PDEs with singular and critical surfaces. Among these, the magnetosphere of a Kerr BH embedded in an external magnetic field, as well as a more complex Kerr-Newman object, seem to be of particular interest. We aim to treat the former problem in future works.
\pagebreak
\appendix
\section{Adaptive training techniques}\label{sec:A}
Following the established literature \citep{wang2023expertsguide, WANG2024116813} as well as the pulsar solution by \cite{rigas2026adaptiveframeworkaxisymmetricpulsar}, we equipped our first-order optimization framework with multiple adaptive elements meant to accelerate convergence and limit the necessity for manual hyperparameter tuning. We attempted an inclusion of collocation point resampling to avoid potential overfitting \citep{Wu_2023}, but found the scheme to be unstable. The adaptive elements listed below, namely Residual-Based Attention and Learning Rate Annealing, proved beneficial in our first-order optimization efforts.
\subsection{Residual-Based Attention}
The PDE term of loss function, given in Eq. \eqref{eq:18}, involves the mean of the PDE residuals across all collocation points. In an attempt to allow for specific areas of the sampling domain, where the residuals are significantly higher, to contribute accordingly to the PDE loss, \cite{Anagnostopoulos24} proposed the method of Residual-Based Attention (RBA). Upon defining the decay parameter $\gamma$ and learning rate $\eta$, their scheme involves multiplying each collocation point residual by weights which are updated as:
\begin{equation}
	\label{eq:27}
	w_{i,j} \rightarrow \gamma w_{i,j} + \eta \frac{\left|\mathcal{R}_i(\boldsymbol{x}_{i,j})\right|}{\max_k\left(\left\{\left|\mathcal{R}_i(\boldsymbol{x}_{i,k})\right|\right\}_{k=1}^{N_i}\right)}.
\end{equation}
\par A feature we detected regardless of our configuration or optimization method was that collocation points closer to the EH contributed relatively higher PDE residuals. This motivated us to include the RBA element to ensure the loss function was not shaped by only a small fraction of all the collocation points. The introduction of curvature-aware optimization, however, proved to be successful even without the implementation of RBA. The vast majority of the collocation points' residuals were now of the same order of magnitude, and no visible trend existed for the residuals to grow near the EH.
\subsection{Learning Rate Annealing}
In principle, the absolute value of each term contributing to the loss function can vary by several orders of magnitude. This is the very reason for the multiplying coefficients to be included, in the sense that they can be manually tuned if necessary. Nonetheless, when several terms are present, such procedure becomes both inefficient and unreliable. Indeed, Eq. \eqref{eq:18} involves $K+1$ terms which may well change in gravity throughout the training. A solution to this inconvenience lies in the Learning Rate Annealing (LRA) algorithm proposed by \cite{Wang21}. The approach is described by the iterative scheme
\begin{equation}
	\label{eq:28}
	\lambda_i\longrightarrow \mathcal{A}\lambda_i+(1-\mathcal{A})\hat{\lambda}_i,\qquad\hat{\lambda}_i=\frac{\sum_j\left|\left|\nabla\mathcal{L}_j(\boldsymbol{\vartheta})\right|\right|_2}{\left|\left|\nabla\mathcal{L}_i(\boldsymbol{\vartheta})\right|\right|_2}
\end{equation}
where $||\cdot||_2$ denotes the $L_2$ norm.
\par We included LRA in our first-order optimization solution. The reasoning was that, due to the instability of the network, we introduced sampling tolerances $\epsilon_u$ and $\epsilon_{\mu}$ and set both equal to $10^{-2}$. As a result, the far-field condition was in fact imposed at a radius of $100r_H$. This condition was, by construction, impossible to absolutely satisfy, thus resulting to a loss higher than that of the PDE by $2$ orders of magnitude, in the early stages of the training. LRA allowed for an adjustment that enhanced convergence. The stability of the curvature-aware method allowed for a reduction of the tolerances to $\epsilon_u=\epsilon_{\mu}=10^{-3}$, thus imposing the far-field condition at $1000r_H$, where its loss was (already from the early stages of the training) of the same order of magnitude as the PDE loss. As a result, we did not include LRA in our second-order solution.

\section{Conformal coordinates}\label{sec:C}
\begin{figure}[pos=htbp]
	\centering
	\includegraphics[width=0.49\linewidth]{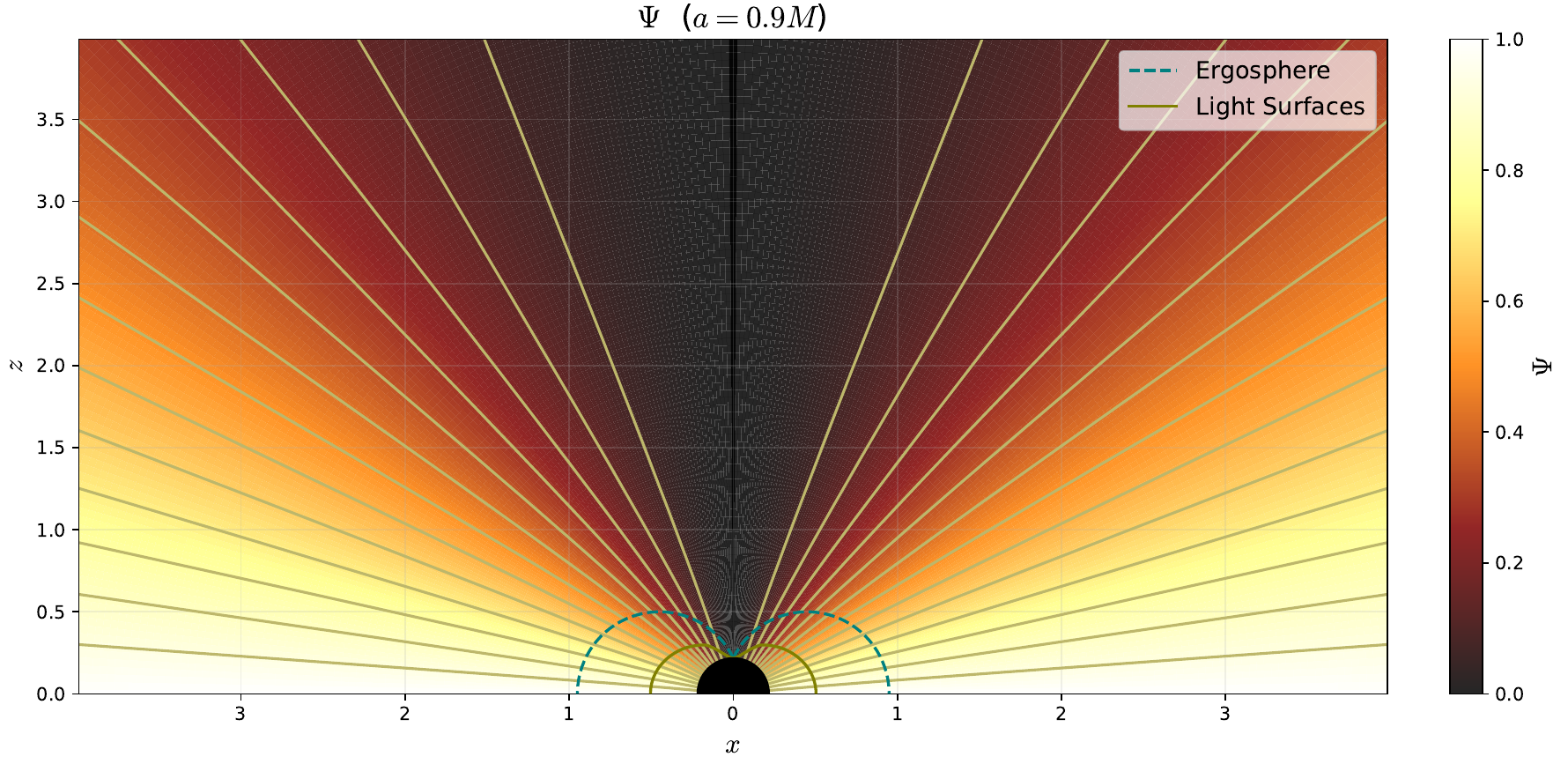}
	\includegraphics[width=0.49\linewidth]{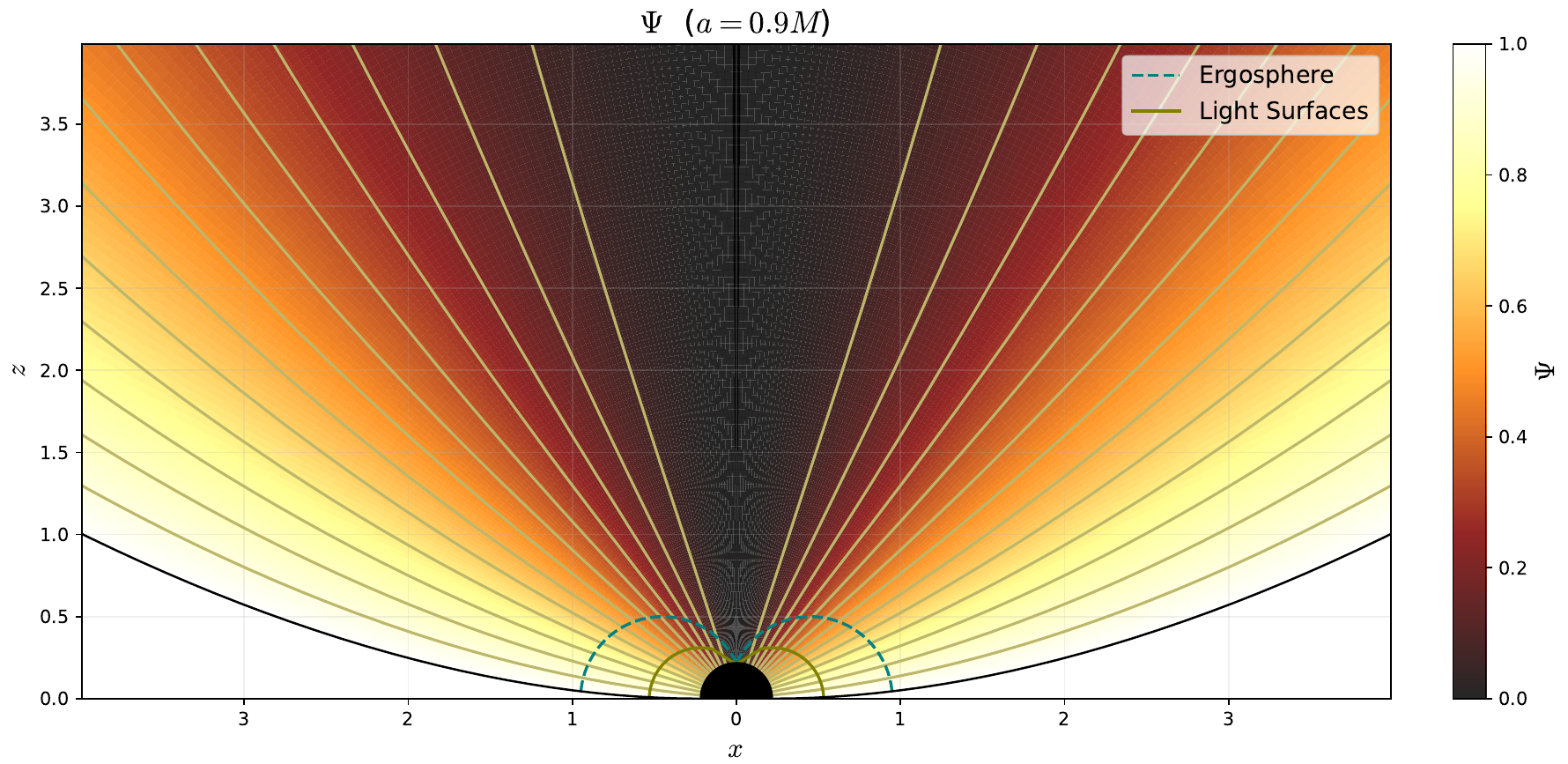}
	\caption{Representation of the field lines in conformal coordinates dictated by Eq. \eqref{eq:29}, for the monopole (left) and paraboloidal (right; $r_0=10$, $\nu=1$) configurations. It is worth noting that the EH radius in these coordinates, $R_H$, vanishes for $a=1$ and already appears significantly smaller for $a=0.9$.}
	\label{fig:C1}
\end{figure}

As we discussed in Section \ref{sec:2}, the magnetic field $\boldsymbol{B}$ can be expressed with respect to the flux function $\Psi$. We solved the GRFFE Grad-Shafranov equation and determined $\Psi$, plotting its isocontours. These, however, do not in general correspond to the field lines of $\boldsymbol{B}$ in General Relativity. Indeed, Eq. \eqref{eq:7} indicates the field lines should penetrate the horizon perpendicularly to it. Not all of our figures exhibit this characteristic; this is because we do not plot the $\boldsymbol{B}$ field lines, but $\Psi=$const. ones. The simplest way to avoid this peculiarity and retrieve the physical field lines is to perform a coordinate transformation such that the $\Psi=$const. lines do indeed correspond to the $\boldsymbol{B}$ field lines. \citet{chantry2020} proposed the transformation:
\begin{equation}
	\label{eq:29}
	R(\tilde{r})=\frac{1}{2}\left(\tilde{r}-1+\sqrt{\tilde{r}^2-2\tilde{r}+\tilde{a}^2}\right), \qquad \tilde{r}=\frac{r}{M},\quad \tilde{a}=\frac{a}{M}
\end{equation}
In these specific conformal coordinates, the $\Psi=$const. lines coincide with the $\boldsymbol{B}$ field lines. We select a monopole and a paraboloidal configuration and plot them in these conformal coordinates in Fig. \ref{fig:C1}.
\section*{Acknowledgments}
The authors, from the OSCARS-funded project MEXANE, acknowledge the OSCARS project, which has received
funding from the European Commission’s Horizon Europe Research and Innovation programme under grant agreement
No. 101129751. GK acknowledges fruitful discussions with Lo\"ic Chantry regarding conformal representations.
\printcredits
\bibliographystyle{cas-model2-names}
\bibliography{cas-refs}
\end{document}